\documentclass[11pt,a4paper]{article}
\usepackage{jheppub}
\usepackage[latin9]{inputenc}
\usepackage{amsmath}
\usepackage{amssymb}
\usepackage{setspace}
\usepackage{graphicx}
\usepackage{babel}
\usepackage[caption=false]{subfig}
\usepackage{mathtools}
\usepackage{bm}

\allowdisplaybreaks

\usepackage{comment}

\author[a]{Patrick~Copinger}
\emailAdd{copinger@hiroshima-u.ac.jp}
\affiliation[a]{International Institute for Sustainability with Knotted Chiral Meta Matter (WPI-SKCM$^2$), Hiroshima University, 1-3-1 Kagamiyama, Higashi-Hiroshima, Hiroshima 739-8531, Japan}
\author[b,c,a]{Minoru~Eto}
\emailAdd{meto@sci.kj.yamagata-u.ac.jp}
\affiliation[b]{Department of Physics, Yamagata University, 
Kojirakawa-machi 1-4-12, Yamagata, Yamagata 990-8560, Japan}
\affiliation[c]{Research and Education Center for Natural Sciences, Keio University, 4-1-1 Hiyoshi, Yokohama, Kanagawa 223-8521, Japan}
\author[d,c,a]{Muneto~Nitta}
\emailAdd{mune.nitta@gmail.com}
\affiliation[d]{Department of Physics, Keio University, 4-1-1 Hiyoshi, Yokohama, Kanagawa 223-8521, Japan}

\title{
Dislocations in QCD: Superconductivity and Anomaly-induced Persistent Current
}

\abstract{
In quantum chromodynamics (QCD), a neutral-pion string in the homogeneous vacuum at nonzero pion mass is unstable because it is attached to a domain wall. We show that this situation changes in a strong magnetic field at finite baryon chemical potential, where the ground state forms a chiral soliton lattice (CSL): the pion string becomes a topologically protected line defect--a dislocation--of the periodic CSL. 
Working in two-flavor chiral perturbation theory with the Wess-Zumino-Witten anomalous coupling, we explicitly construct edge, screw, and circular edge dislocations and show that they carry an integer Burgers winding \(n\in\mathbb{Z}\), namely the winding of the lattice displacement associated with the compact translational zero mode (phason) of the CSL background. We further show that the dislocation core develops charged-pion degrees of freedom, turning these defects into superconducting dislocations with anomaly-induced persistent electromagnetic currents. Persistent currents flow along straight edge and screw dislocations, while a circular edge dislocation exhibits quantized winding sectors and an anomaly-biased Little--Parks structure, in which phase slips produce discontinuous changes of both the circulating current and the baryon number. We finally discuss the topology of these defects in the chiral limit, where the independent translational phason is lost but the line defect remains topological: its protection changes from the Burgers winding of the emergent CSL to the winding of the translation--axial-locked neutral-pion phase.
}

\begin{document}
\maketitle


\section{Introduction}
\label{sec:introduction}

Crystalline order need not be built from microscopic atoms. Whenever a condensate or a quantum field develops a spatially periodic ground state, continuous translations are spontaneously broken and the resulting emergent crystal can support dislocations. Such defects are especially rich in a continuum field theory. Whereas the core of an atomic dislocation is primarily a region in which crystalline order is lost, the core of a field-theoretic dislocation can explore directions in the target space that are absent in the asymptotic lattice. It can therefore acquire internal collective coordinates, topological charges, and transport properties. In this work, we show that such physics is realized in quantum chromodynamics (QCD): the neutral-pion chiral soliton lattice in a strong magnetic field supports topological dislocations whose cores become superconducting and carry anomaly-induced persistent currents.

For orientation, dislocations in ordinary crystals are linear
topological defects character\-ized by a mismatch of the periodic order
\cite{Volterra:1907}.  Their motion carries plastic deformation
\cite{Orowan:1934,Polanyi:1934,Taylor:1934}; standard treatments can
be found in refs.~\cite{Hull:2001,Anderson:2017}.  The periodic
potential experienced by a dislocation led historically to the
discrete sine-Gordon, or Frenkel--Kontorova, description
\cite{frenkel1939theory,Peierls_1940,nabarro1947dislocations,
Braun:1998,Braun2004}.\footnote{
This was one of the earliest appearances of the sine-Gordon model in
physics.
}
In two dimensions, the unbinding of dislocations is central to the
Kosterlitz--Thouless--Halperin--Nelson--Young theory of melting
\cite{Kosterlitz:1972,Kosterlitz:1973xp,
PhysRevLett.41.121,PhysRevB.19.2457,
PhysRevB.19.1855,1520312}, built on the
Berezinskii--Kost\-erlitz--Thouless mechanism
\cite{Berezinsky:1970fr,Berezinsky:1970-2,
Kosterlitz:1972,Kosterlitz:1973xp}.
In three dimensions, dislocations are strings and are classified as
edge, screw, or mixed according to the relation between their line
direction and Burgers vector.  Shear generates loops through the
Frank--Read mechanism~\cite{PhysRev.79.722}, and dislocation-loop
proliferation plays an important role in the melting of
three-dimensional solids and smectics
\cite{Helfrich:1978,PhysRevB.24.363,Moreau_2006,1520312}.
Their lines can also form knots and links
\cite{PhysRevLett.131.128101,Pieranski13112024,Kamien_2016,
severino2024dislocationsfibrationstopologicalstructure}, and the
interplay of dislocations and disclinations has recently become
important in fracton physics~\cite{Gromov:2022cxa}.

The topological classification does not refer to atoms themselves,
but to broken transla\-tions.  For a one-dimensional periodic order of
period $\ell$,
\begin{equation}
 {\mathbb R}_{z}\longrightarrow \ell{\mathbb Z},
 \qquad
 {\mathbb R}_{z}/\ell{\mathbb Z}\simeq S^{1}_{\rm ph},
 \label{eq:intro_translation_breaking}
\end{equation}
and therefore
\begin{equation}
 \pi_{1}(S^{1}_{\rm ph})\simeq{\mathbb Z}.
 \label{eq:intro_phason_pi1}
\end{equation}
The corresponding integer is the Burgers winding.  This immediately
extends the notion of a dislocation to any periodically modulated
ground state.  The important extra question in a field theory is what
the fields do when the phason winding forces the periodic order to
terminate or become singular at the core.

Spatially modulated condensates occur in systems ranging from
superconductors and ultracold atoms to dense QCD.  Familiar examples
are the Fulde--Ferrell--Larkin--Ovchinnikov states
\cite{Fulde:1964zz,Larkin:1964wok}: the FF state has a monotonic phase
rotation~\cite{Fulde:1964zz}, the LO state is an array of kinks and
antikinks~\cite{Larkin:1964wok,Machida:1984zz}, and more general
self-consistent condensates combine these structures
\cite{Basar:2008im,Basar:2008ki}.  Their realizations have been
discussed in condensed matter, ultracold gases, and QCD
\cite{Casalbuoni:2003wh,Anglani:2013gfu}.\footnote{
Spatially modulated vacua also arise in relativistic scalar theories
with unconventional derivative terms
\cite{Nitta:2017mgk,Nitta:2017yuf,
Gudnason:2018bqb,BjarkeGudnason:2018aij}.
}
Another important class is the chiral soliton lattice (CSL), a
periodic array of sine-Gordon-type solitons.  CSLs are realized in
chiral magnets
\cite{togawa2012chiral,togawa2016symmetry,KISHINE20151,
PhysRevB.97.184303,PhysRevB.65.064433,Ross:2020orc,
Amari:2023gqv,Amari:2023bmx,Amari:2024jxx}
through the Dzyaloshinskii--Moriya interaction
\cite{Dzyaloshinskii,Moriya:1960zz}, and in cholesteric or smectic
liquid crystals~\cite{Chandrasekhar:1992,DEGENNES1968163}.
Magnetic CSLs are also being explored for information processing,
magnetic storage, and sensing~\cite{togawa2016symmetry}.

In low-energy QCD, the chiral anomaly can favor a neutral-pion CSL at
finite baryon density and strong magnetic field
\cite{Son:2007ny,Eto:2012qd,Brauner:2016pko,Chen:2021vou,
Gronli:2022cri,Evans:2022hwr,Evans:2023hms},
or in rapidly rotating matter
\cite{Huang:2017pqe,Nishimura:2020odq,
Eto:2021gyy,Eto:2023rzd}.  These two realizations are associated with
the chiral magnetic effect
\cite{Son:2004tq,Son:2007ny}
and the chiral vortical effect
\cite{Vilenkin:1979ui,Vilenkin:1980zv,Son:2009tf},
respectively.  Thermal effects and related generalizations have been
studied in
refs.~\cite{Brauner:2017uiu,Brauner:2017mui,Brauner:2021sci,
Yamada:2021jhy,Brauner:2019aid,Brauner:2019rjg,Nitta:2024xcu}.
When neutral-pion and $\eta$ soliton
lattices coexist, their generally incommensurate periods can produce
mixed soliton lattices 
\cite{Qiu:2023guy}.
The CSL has also been studied in holographic QCD in a strong magnetic
field~\cite{Amano:2025iwi}
and rapid rotation~\cite{Amano:2026faw}.
More recently, the CSL has been investigated in inhomogeneous magnetic
fields~\cite{Brauner:2026goi}, and a higher-form formulation has been
developed in which the soliton walls, strings, and the CSL phonon admit
a direct description in terms of higher-form gauge fields~\cite{Ookouchi:2026jua}.

The soliton worldvolumes also carry orientational degrees of freedom.
Their Skyrmion textures lead, at sufficiently large baryon chemical
potential, to the domain-wall Skyrmion (DWSk) phase in a magnetic
field
\cite{Eto:2025fkt,Eto:2023wul,Amari:2024fbo,
Amari:2024mip,Amari:2025twm}
or under rapid rotation~\cite{Eto:2023tuu}.  More recently, a
half-period worldvolume description has shown that the minimal DWSk is
a fermion with baryon number one, while the previously studied
full-period DWSk with baryon number two can separate into two such
fermionic constituents without energy cost~\cite{Copinger:2025rpo,Copinger:2026col}.

Another relevant topological object in low-energy QCD is the pion string. Pion strings are embedded defects and are known to be unstable in the vacuum, while their possible stabilization by thermal, plasma, and dense-medium effects has been studied in refs.~\cite{Zhang:1997is,Nagasawa:1999iv,Karouby:2012yz,Berera:2016nzb}. At nonzero pion mass, a neutral-pion string in the homogeneous vacuum is furthermore attached to a domain wall and is therefore not a stable isolated string. In the CSL background, however, the same neutral-pion string acquires a qualitatively different interpretation: it becomes a dislocation of the periodic soliton lattice. As we show below, this converts the otherwise unstable string into a topologically protected line defect characterized by the Burgers winding of the CSL.

Dislocations have already been identified in a number of emergent
periodic media, but their meaning depends strongly on the underlying
order parameter.  In generic incommen\-surate Weyl charge-density-wave
(CDW) states, the complex CDW order parameter has an unpinned phase,
and axion strings are realized as edge or screw dislocations of the
CDW
\cite{PhysRevB.87.161107,Roy:2014mia,
PhysRevB.102.115159,Gooth:2019}.\footnote{
The screw dislocation of the underlying atomic lattice considered in
ref.~\cite{PhysRevB.94.085102} is a distinct geometric defect, which
can interact and braid with a dynamical axion string, namely a vortex
of the CDW order parameter.
}
In genuine soliton lattices, edge dislocations of magnetic CSLs have
been studied in two dimensions
\cite{Schoenherr:2018,PhysRevB.106.224428}, and screw dislocations in
three-dimensional chiral magnets were found in
ref.~\cite{PhysRevLett.128.157204}.  Related defects occur in chiral
liquid crystals~\cite{Smalyukh:2020zin}, smectics
\cite{PhysRevE.109.L012701,PhysRevLett.131.128101,
Pieranski13112024,Kamien_2016,
severino2024dislocationsfibrationstopologicalstructure,Kamien_2006},
and FFLO states, where a dislocation can bind half of the magnetic flux
of an elementary vortex~\cite{Agterberg_2008}.  Abrikosov vortex
lattices support edge dislocations in two dimensions
\cite{PhysRevLett.67.1926} and screw dislocations in three dimensions
\cite{PhysRevB.34.494,PhysRevLett.57.1347,
PhysRevB.34.6514,PhysRevB.41.1910,PhysRevB.51.11887},
while skyrmion lattices in frustrated magnets admit edge
dislocations~\cite{shimizu2023crystallization}.

The Weyl-CDW example is conceptually close to, but topologically
different from, the QCD dislocation studied here.  For a
single-component incommensurate CDW,
\begin{equation}
 \Delta_{\rm CDW}(\boldsymbol{x})
 =
 |\Delta_{\rm CDW}|
 \exp\left[
 i\boldsymbol{Q}\cdot\boldsymbol{x}
 +i\theta(\boldsymbol{x})
 \right],
 \label{eq:intro_Weyl_CDW_order}
\end{equation}
the defect-free modulation is a uniform phase gradient, and a
dislocation obeying
\begin{equation}
 \oint_{\mathcal C}d\theta=2\pi n
 \label{eq:intro_Weyl_CDW_winding}
\end{equation}
is, at the level of the order parameter, an ordinary
U$(1)$ vortex superposed on that background.  The same basic
phase-field description appears in simple one-component CDWs and in
the conventional complex-order-parameter description of smectics,
although smectic boundary conditions enrich the topology of edge and
screw defects~\cite{Kamien_2016,Kamien_2006}; multi\-component
pair-density-wave states are richer still because dislocations can be
bound to fractional superconducting vortices~\cite{Agterberg_2008}.

At zero magnetic field, by contrast, the neutral-pion circle of massless two-flavor QCD is embedded in the simply connected chiral manifold SU$(2)\simeq S^{3}$ and therefore does not support an absolutely topological vortex. In a nonzero magnetic field, however, the charged-pion directions are lifted and the surviving neutral-pion axial U$(1)_{A}^{\tau^{3}}$ provides a compact ground-state orbit. The uniform chiral spiral locks this internal U$(1)$ to translations, so that its dislocation is equivalently a topological neutral-pion vortex. A nonzero pion mass changes the origin of the topology again: the axial U$(1)$ is explicitly broken, while the periodic CSL produces an independent compact translational phason,
\begin{equation}
 S^{1}_{\rm ph}
 \simeq
 {\mathbb R}_{z}/\ell{\mathbb Z},
 \qquad
 \pi_{1}(S^{1}_{\rm ph})\simeq{\mathbb Z}.
 \label{eq:intro_massive_QCD_phason}
\end{equation}
The resulting massive-QCD dislocation is therefore protected by the emergent crystalline order of the CSL.

In ref.~\cite{Eto:2025ebz}, we studied the crystallization dynamics of
CSLs in continuum field theories and showed explicitly how
dislocations participate in the formation of the lattice.  This
complements earlier studies of CSL formation by quantum nucleation
\cite{Eto:2022lhu,Higaki:2022gnw}.  Edge--anti-edge pairs mediate the
growth and rearrangement of soliton sheets in two dimen\-sions, while
edge, screw, and mixed dislocations, including helical and stable
double-helical structures, arise in three dimensions.  That work
established that dislocations are not merely formal defects of an
effective phase field, but dynamical objects in an emergent solitonic
crystal.  It did not, however, address a specifically QCD question:
how the full pion field resolves a dislocation core and what quantum
numbers and currents the resolved core carries.

There is a closely related mechanism in other topological structures
of low-energy QCD.  A vortex formed mainly by one pion component can
develop another pion component in its core, and a winding or
longitudinal modulation of this core field can promote the vortex to a
baryonic object carrying the bulk Skyrmion charge.  In QCD at finite
isospin and baryon chemical potentials, a charged-pion vortex can
support a neutral-pion configuration in its core, giving rise to a
baryonic vortex and, at finite density, a baryonic vortex phase
\cite{Qiu:2024zpg}.  Related baryonic vortices also arise in rotating
nuclear matter, where both local and global vortex configurations can
carry baryon number through nontrivial pion structure in their cores
\cite{Mameda:2026kyp}.
When the pion mass is included, the simple core-modulation picture is
modified: charged- and neutral-pion vortices can form a linked
configuration, and their linking number realizes the baryon number
\cite{Hamada:2025inf}.  The role of these massive baryonic vortex
configurations in the broader phase structure of QCD in a magnetic
field with baryon and isospin chemical potentials has been further
studied in ref.~\cite{Hamada:2026uec}.

The present problem is the complementary one.  The asymptotic object
is not a pion vortex but a periodic neutral-pion CSL, and the primary
topological charge of its defect is the Burgers winding of the
translational phason.  When a CSL sheet terminates on a dislocation,
the neutral-pion description alone is singular.  The full
${\rm SU}(2)$ pion field can resolve the core by turning into the
charged-pion directions, leaving a compact charged-pion phase as a
low-energy degree of freedom on the dislocation.  The Wess--Zumino--Witten (WZW) term then couples this core phase to
the baryon chemical potential.  The anomaly-induced terms in nuclear
and quark matter under magnetic fields and rotation, including their
formulation through the WZW action, have recently been revisited in
ref.~\cite{Amano:2026jsv}.  This mechanism is reminiscent of Witten's
superconducting string~\cite{Witten:1984eb}, but here both the host
defect and its current arise within the leading-order chiral effective
theory of QCD.

In this paper, we present, to the best of our knowledge, the first
explicit construction of dislocations in QCD.  Working in two-flavor
leading-order chiral perturbation theory supplemented by the WZW term,
we construct edge, screw, and circular edge dislocations of the neutral-pion
CSL in a magnetic field.  For nonzero pion mass, the CSL breaks
continuous translations to a discrete subgroup, and the dislocation
is a genuine topological defect classified by
\begin{equation}
 \pi_{1}(S^{1}_{\rm ph})\simeq{\mathbb Z}.
 \label{eq:intro_QCD_dislocation_pi1}
\end{equation}
The $S^{1}_{\rm ph}$ factor is the translational phason of the
periodic CSL.  It is distinct from the
$\mathbb{C}P^{1}\simeq S^{2}$ orientational collective coordinate of
a complete chiral-soliton profile, which is lifted by electromagnetic
effects and does not generate the Burgers charge.

Our second central result is that these QCD dislocations are
superconducting dislocati\-ons carrying anomaly-induced persistent
electromagnetic currents. By resolving their cores with charged pions, we
derive the effective theory of the localized phase $\phi$. The WZW
term induces a preferred spatial gradient of $\phi$ at finite baryon
chemical potential, and hence a persistent electromagnetic current
along edge and screw dislocations. A circular edge dislocation supports
a circulating current subject to the quantization of the compact phase.
Its winding sectors exhibit the familiar Little--Parks-type
parabolic structure of a superconducting ring threaded by magnetic flux
\cite{Little:1962,Yoshii:2015FFLORing}. In the present system, however,
the WZW term provides an additional bias among these branches through
their baryon number. The circular dislocation therefore realizes an
anomaly-biased Little--Parks system, in which neighboring winding
sectors undergo phase slips accompanied by discontinuous jumps of both
the persistent current and the baryon number.
The resulting supercurrent is closely related to anomaly-induced
transport along axial vortices in dense QCD \cite{Son:2004tq}.

The origin of the topology changes in the chiral limit. The CSL becomes a uniform chiral spiral, and translation is locked to the neutral-pion axial U$(1)_{A}^{\tau^{3}}$ rotation. The independent translational phason of the massive CSL is therefore lost as a separate collective coordinate, but the translation--axial-locked ground-state manifold remains compact, with $\pi_{1}=\mathbb{Z}$. The chiral-limit dislocation remains topological and can equivalently be viewed as a neutral-pion vortex embedded in the uniform spiral.

Finally, twisting the charged-pion phase along a closed dislocation
ring gives a bulk Skyrmion charge
\begin{equation}
 N_{B}\in\pi_{3}[{\rm SU}(2)]\simeq{\mathbb Z}.
\end{equation}
When the grand potential of a minimally twisted circular edge becomes negative,
such baryonic loops nucleate and proliferate.  This provides a
dislocation-loop description of the CSL--DWSk instability
\cite{Eto:2025fkt}.  It is geometrically analogous to phase
transitions driven by dislocation-loop proliferation in solids and
smectics~\cite{PhysRevB.24.363}, although here the driving term is the
WZW-induced baryon number at finite chemical potential rather than
thermal entropy.  At nonzero pion mass, a circular edge dislocation also opens
and deforms a localized sine-Gordon soliton sheet.  Relating this
finite-mass loop quantitatively to the DWSk phase therefore requires a
separate analysis and is left for future work.

This paper is organized as follows. In sec.~\ref{sec:csl}, we review the neutral-pion CSL in two-flavor chiral perturbation theory in the presence of the WZW term. In sec.~\ref{sec:dislocations}, we formulate the topology and collective-coordinate description of the CSL dislocations, construct edge, screw, and circular edge dislocations, and derive the effective theory of their charged-pion cores. In sec.~\ref{sec:supercurrents}, we study the superconducting properties of these defects, including the anomaly-induced persistent currents and the biased Little--Parks structure of circular dislocations. In sec.~\ref{sec:chiral_limit}, we discuss the change in the origin of the line-defect topology in the chiral limit and the relation between twisted circular dislocations, baryon number, and the DWSk transition. Finally, sec.~\ref{sec:summary} summarizes our results and discusses future directions.
A broader comparison of the line-defect topology in the QCD CSL with that in related systems is presented in Appendix~\ref{app:topology_comparison}.

We work in Minkowski spacetime with mostly minus signature in (3+1)-dimensions.
Our totally antisymmetric (3+1)-dimensional tensor is defined by $\epsilon^{0123}=-\epsilon_{0123}=1$.

\section{Chiral soliton lattice: a review}
\label{sec:csl}

Before discussing how edge and screw dislocations provide a dynamical
catalysis to the ground states of the CSL
in QCD in a strong magnetic field, let us first turn our attention
to the known CSL structure, and provide a review. We confine our attention
to the low-energy effective description of QCD given by chiral perturbation
theory, whose Lagrangian with WZW term inclusion is $\mathcal{L}=\mathcal{L}_{\textrm{ChPT}}+\mathcal{L}_{\textrm{WZW}}$
where the respective contributions read
\begin{align}
\mathcal{L}_{\textrm{ChPT}} & =\frac{f_{\pi}^{2}}{4}\mathrm{tr}\bigl(D_{\mu}\Sigma^{\dagger}D^{\mu}\Sigma\bigr)-\frac{f_{\pi}^{2}m_{\pi}^{2}}{4}\bigl(2-\Sigma-\Sigma^{\dagger}\bigr)\,,\label{eq:L_ChPT}\\
\mathcal{L}_{\textrm{WZW}} & =-A_{\mu}^{B}j_{\textrm{B}}^{\mu}=A_{\mu}^{B}\frac{\epsilon^{\mu\nu\alpha\beta}}{24\pi^{2}}\mathrm{tr}\bigl(L_{\nu}L_{\alpha}L_{\beta}-3ie\partial_{\nu}[A_{\alpha}Q(L_{\beta}+R_{\beta})]\bigr)\,.\label{eq:L_WZW}
\end{align}
Here $f_{\pi}$ is the pion decay constant and $m_{\pi}$ is the pion
mass. Also, we have that $L_{\mu}=\Sigma\partial_{\mu}\Sigma^{\dagger}$
and $R_{\mu}=(\partial_{\mu}\Sigma^{\dagger})\Sigma$. Note in this
work apart from the WZW term we truncate our expression to $\mathcal{O}(p^{2})$ for characteristic pion momentum scale $p$,
and do not treat the Skyrme term. The covariant derivative here is
defined as
\begin{equation}\label{eq:covariant}
D_{\mu}\Sigma=\partial_{\mu}\Sigma+ieA_{\mu}[Q,\Sigma]\,,
\end{equation}
where $Q=\tau_{3}/2+\boldsymbol{1}_{2}/6$.
Throughout this work, we employ the electromagnetic power counting
\begin{equation}
\partial_\mu,\ m_\pi=\mathcal{O}(p),\qquad
A_\mu=\mathcal{O}(p^0),\qquad
e=\mathcal{O}(p),\qquad
A_\mu^B=\mathcal{O}(p^{-1}) 
\end{equation}
so that $eA_\mu=\mathcal{O}(p)$ and the covariant derivative
$D_\mu=\mathcal{O}(p)$. With this assignment,
$F_{\mu\nu}=\mathcal{O}(p)$ and the Maxwell term
$-\frac14F_{\mu\nu}F^{\mu\nu}$ is of $\mathcal{O}(p^2)$.
Moreover, since the baryon current starts at $\mathcal{O}(p^3)$,
$A_\mu^B j_B^\mu$ is also of $\mathcal{O}(p^2)$.
This counting has been employed in analyses of magnetized chiral
perturbation theory, see for example
refs.~\cite{Gronli:2022cri,Evans:2022hwr}.

The CSL is determined from the neutral pion contribution, therefore
let us write
\begin{equation}\label{eq:sigma0}
\Sigma_{0}=\exp(i\tau_{3}\alpha_{\text{CSL}})\,.
\end{equation}
The charged pions can be further determined with an SU$(2)_{V}$ transformation
such that for $g\in$ SU$(2)_{V}$ $\Sigma=g^{\dagger}\Sigma_{0} g$.
However, first considering only the neutral part, the effective Lagrangian
is found as
\begin{align}
\mathcal{L}_{\textrm{ChPT}} & =-\frac{f_{\pi}}{2}(\partial_{z}\alpha_{\text{CSL}})^{2}-f_{\pi}^{2}m_{\pi}^{2}(1-\cos\alpha_{\text{CSL}})\,,\\
\mathcal{L}_{\textrm{WZW}} & =\frac{eB\mu_{B}}{4\pi^{2}}\partial_{z}\alpha_{\text{CSL}}\,,
\end{align}
whose corresponding equation of motion describes a sine-Gordon equation
with $\partial_{z}^{2}\alpha_{\text{CSL}}=m_{\pi}^{2}\sin\alpha_{\text{CSL}}$.
The full and exact solution is known as
\begin{equation}
\alpha_{\text{CSL}}=2\mathrm{am}\Bigl(\frac{m_{\pi}z}{\kappa},\kappa\Bigr)+\pi\,,
\end{equation}
where the elliptic modulus controls the periodicity of the CSL, and
is bound as $0\leq\kappa\leq1$. The above solutions describing the
CSL obey $\chi_{3}^{\textrm{CSL}}(z+\ell)=\chi_{3}^{\textrm{CSL}}(z)+2\pi$
with period $\ell=2\kappa K(\kappa)/m_{\pi}$. Having shown the basics of the CSL, let us now explore dislocations embedded within the domain-wall and their topology.

\section{Dislocations on the chiral soliton lattice}
\label{sec:dislocations}

\subsection{Stabilization and topology of neutral-pion strings in the CSL}
\label{sec:massive_CSL_topology}

We first explain why the dislocations considered below are genuine
topological defects of the massive CSL.  At every point in physical
space, the pion field takes a value in
\begin{equation}
 \Sigma(\boldsymbol{x})\in {\rm SU}(2)\simeq S^{3}.
 \label{eq:pion_target_S3}
\end{equation}
The orientational sphere of a chiral soliton is not an additional
pointwise factor of this target space.  Rather, it labels a family of
complete solitonic paths in ${\rm SU}(2)$.  A uniformly oriented
chiral soliton may be written schematically as
\begin{equation}
 \Sigma_{\boldsymbol{n},z_{0}}(z)
 =
 \exp\left[
 i\alpha_{\rm sol}(z-z_{0})\,
 \boldsymbol{n}\cdot\boldsymbol{\tau}
 \right],
 \qquad
 \boldsymbol{n}\in
 \frac{{\rm SU}(2)_{V}}{{\rm U}(1)_{V3}}
 \simeq \mathbb{C}P^{1}\simeq S^{2}.
 \label{eq:single_soliton_collective_coordinates}
\end{equation}
Thus, the $S^{2}$ factor is the orientational modulus of the entire
chiral-soliton profile, whereas $z_{0}$ is its position.

For a periodic CSL with $m_{\pi}\neq0$, a common translation of the
lattice by one period gives the same configuration,
\begin{equation}
 \alpha_{\rm CSL}(z+\ell)
 =
 \alpha_{\rm CSL}(z)+2\pi,
 \qquad
 \Sigma_{0}(z+\ell)=\Sigma_{0}(z).
 \label{eq:massive_CSL_periodicity}
\end{equation}
Continuous translations are therefore spontaneously broken according
to
\begin{equation}
 \mathbb{R}_{z}\longrightarrow \ell\mathbb{Z}.
 \label{eq:massive_translation_breaking}
\end{equation}
Neglecting the electromagnetic lifting of the orientational modes,
the collective-coordinate space of a uniformly oriented massive CSL
is consequently
\begin{align}
 \mathcal{M}_{m}^{\rm coll}
 &\simeq
 \frac{{\rm SU}(2)_{V}}{{\rm U}(1)_{V3}}
 \times
 \frac{\mathbb{R}_{z}}{\ell\mathbb{Z}}
 \simeq
 \mathbb{C}P^{1}_{\rm ori}\times S^{1}_{\rm ph}.
 \label{eq:massive_CSL_collective_space}
\end{align}
Here $\mathbb{C}P^{1}_{\rm ori}$ is the common orientational modulus
of the constituent chiral solitons, while
$S^{1}_{\rm ph}$ is the translational phason of the lattice.

In the physical electromagnetic theory, the external magnetic field
lifts the charged-pion orientations and hence the
$\mathbb{C}P^{1}_{\rm ori}$ is not an exact degeneracy. 
The phason circle, however, remains an exact degeneracy associated with a common translation of the lattice, even at nonzero pion mass. Thus the exact manifold relevant for the dislocation classification is
\begin{equation}
 \mathcal{M}_{m}^{\rm exact}\simeq S^{1}_{\rm ph},
 \label{eq:massive_CSL_exact_manifold}
\end{equation}
and both descriptions give
\begin{equation}
 \pi_{1}\left(\mathcal{M}_{m}^{\rm coll}\right)
 =
 \pi_{1}\left(\mathcal{M}_{m}^{\rm exact}\right)
 \simeq
 \mathbb{Z}.
 \label{eq:massive_CSL_pi1}
\end{equation}
The nontrivial fundamental group comes entirely from the
translational $S^{1}_{\rm ph}$ factor.

This statement concerns the topology of a dislocation of the
\emph{periodic lattice}; it does not imply that an isolated massive
chiral soliton is itself topological in the full pion field space.
An isolated neutral-pion soliton can be deformed through the
charged-pion directions of ${\rm SU}(2)$.  By contrast, the
dislocation charge is the winding of the asymptotic position of the
entire CSL and cannot be removed by a deformation confined to the
defect core.

The geometrical long-wavelength description of a distorted CSL uses
a displacement field $u(\boldsymbol{x})$,
\begin{equation}
 \Sigma_{u}(\boldsymbol{x})
 =
 \exp\left[
 i\tau_{3}\alpha_{\rm CSL}
 \bigl(z-u(\boldsymbol{x})\bigr)
 \right].
 \label{eq:displaced_CSL}
\end{equation}
Around a dislocation, $u$ is multivalued and obeys
\begin{equation}
 \oint_{\mathcal C}du=n\ell,
 \qquad
 b=n\ell,
 \qquad
 n\in\mathbb{Z},
 \label{eq:Burgers_vector_CSL}
\end{equation}
where $\mathcal C$ encircles the defect and $b$ is the Burgers
vector.  Introducing the compact phason
\begin{equation}
 \Theta=\frac{2\pi}{\ell}u
 \quad
 \text{up to the orientation convention},
 \label{eq:Theta_displacement_relation}
\end{equation}
the same charge is
\begin{equation}
 \frac{1}{2\pi}
 \oint_{\mathcal C}d\Theta=n.
 \label{eq:dislocation_winding}
\end{equation}

\subsection{Edge, screw, and circular edge dislocations}
\label{sec:edge_screw_ring_ansatze}

For the analytic treatment below, we represent the compact phason
winding by the conven\-ient field ansatz
\begin{equation}
 \alpha_{\rm CSL}(z)
 \longrightarrow
 \alpha(\boldsymbol{x})
 =
 \alpha_{\rm CSL}(z)+\Theta(\boldsymbol{x}).
 \label{eq:alpha}
\end{equation}
This ansatz has the required monodromy
$\Delta\alpha=2\pi n$ around the defect.  For a nonlinear massive CSL,
it should be regarded as a phase-field representative of the
dislocation rather than as an exact rigid translation of the profile
in eq.~\eqref{eq:displaced_CSL}; the two coincide exactly for the
uniform chiral spiral discussed in sec.~\ref{sec:chiral_limit}.

\begin{figure}
 \centering
 \includegraphics[scale=0.7]
 {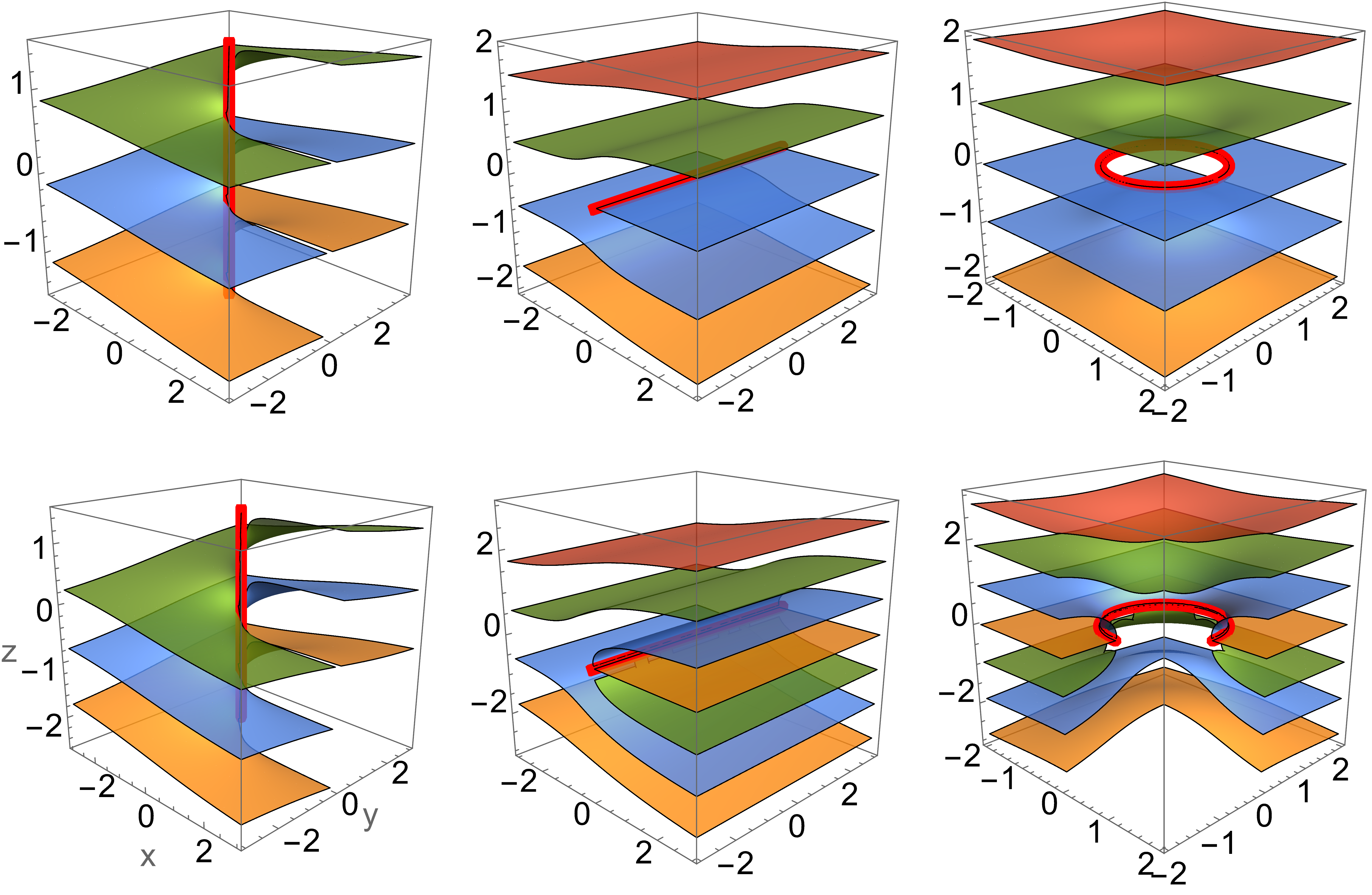}
 \caption{Schematic configurations of screw, edge, and circular edge
 dislocations of the CSL;~\eqref{eq:alpha}, $\alpha(\bm{x})$ is plotted for each. $x$, $y$, and $z$ coordinates are all given in units of $\ell=2\kappa K(\kappa)/m_{\pi}$. Phase isosurfaces are colored planes, and pion strings are represented with red lines. (top left) screw dislocation with $n=1$; notice the dislocation shifts the phase by one domain wall. (bottom left) $n=2$; here the shift occurs over two domain walls. (top middle) edge dislocation with $n=1$ and (bottom middle) $n=2$; notice here the edge dislocation splits the phase with higher multiplicity entering with higher winding number. (top right) circular edge dislocation with $n=1$ and (bottom right) $n=2$; here we see a similar phase structure as for the straight edge dislocation in the radial direction. However the phase admits a closed and quantized structure along the circular edge.}
 \label{fig:dislocations}
\end{figure}

We consider three representative configurations:
\begin{align}
 \text{edge:}\qquad
 &\Theta(\boldsymbol{x})
 =
 n\arctan\left(\frac{z}{x}\right),
 \label{eq:edgeTheta}\\
 \text{screw:}\qquad
 &\Theta(\boldsymbol{x})
 =
 n\arctan\left(\frac{y}{x}\right),
 \label{eq:screwTheta}\\
 \text{circular edge:}\qquad
 &\Theta(\boldsymbol{x})
 =
 n\arctan\left(
 \frac{z}{\sqrt{x^{2}+y^{2}}-R}
 \right),
 \label{eq:ringTheta}
\end{align}
whose phases can be seen in fig.~\ref{fig:dislocations} for differing winding numbers. Here, $R$ is the radius of the circular dislocation core. The magnetic field and the direction normal to the CSL sheets are
taken along the $z$ axis.  Each arctangent is understood as a
multivalued phase.

To gain a better understanding of the topological characteristics of the three dislocations, we make use of cylindrical coordinate for both the edge and screw dislocations and toroidal coordinates for the circular edge dislocations. For the edge dislocation, we use cylindrical coordinates
$(r,\theta,y)$ with the $y$ axis as the cylinder axis:
\begin{equation}\label{eq:edge_coor}
    \text{edge:}\qquad x=r\cos \theta \,,\quad z = r \sin \theta\,,
\end{equation}
where $r=\sqrt{x^2+z^2}$. For the screw dislocation, we use cylindrical coordinates
$(\rho,\vartheta,z)$ with the $z$ axis as the cylinder axis:
\begin{equation}\label{eq:screw_coor}
    \text{screw:}\qquad x= \rho \cos \vartheta\,,\quad y= \rho \sin \vartheta\,,
\end{equation}
where $\rho=\sqrt{x^2+y^2}$. For the circular edge dislocation, we introduce toroidal
coordinates $(\rho_\perp,\beta,\vartheta)$ in terms of
the cylindrical coordinates $(\rho,\vartheta,z)$:
\begin{equation}\label{eq:ring_coor}
    \text{circular edge:}\qquad\rho  =\rho_{\perp}\cos\beta+R\,,\quad z=\rho_{\perp}\sin\beta\,,
\end{equation}
where $\rho_\perp=\sqrt{(\rho-R)^2+z^2}$.
$R$ here measures the circular edge's major radius given in eq.~\eqref{eq:ringTheta} from the $z$ axis to the center of the torus's tube. $\rho_\perp$ measures the circular edge's minor radius from the center of the tube. And $\vartheta$ is the same as it is for the screw dislocation case in eq.~\eqref{eq:screw_coor}. Now let us look at effective theories of each dislocation, beginning with an effective Lagrangian incorporating several features common to each.

\subsection{Effective Lagrangian under dislocations}

Given our setup for various dislocations of the CSL, let us now analyze their effective theory. As with the CSL for neutral pions only discussed in sec.~\ref{sec:csl}, we can build an effective theory by expanding about the CSL in ChPT (here again up to $\mathcal{O}(p^2)$ for characteristic pion momentum scale $p$). However, to study the dislocation in the most general setting possible we expand not about the isospin rotation ($\Sigma_0\to\Sigma=g \Sigma_0 g^\dagger$), but rather for the more general $\Sigma\to L\Sigma_0 R^\dagger$. Gaining insight from the case of a neutral pion string~\cite{Amari:2024mip} (which would be the appropriate starting point for an edge dislocation case) let us parametrize the pion field as
\begin{equation}\label{eq:Sigma}
\Sigma=\begin{pmatrix}fe^{i\alpha} & -\sqrt{1-f^{2}}e^{i\phi}\\
\sqrt{1-f^{2}}e^{-i\phi} & fe^{-i\alpha}
\end{pmatrix}\,.
\end{equation}
We have that $\det\Sigma=1$ and $\alpha$ is given by eq.~\eqref{eq:alpha}. For the time being we keep dependence within $f$ and $\phi$ arbitrary, later specializing for each dislocation case as is appropriate. $f$ describes a mixing function, that we refer to as the profile function, and the condensation of charged pions. Indeed for $f=1$ we recover the neutral pion case in eq.~\eqref{eq:sigma0}, and for $f=0$ one has no neutral pions. 
$\varphi$ measures the phase of the charged pions. In the presence of a dislocation winding, a nontrivial winding of $\varphi$ contributes to the baryon number through the WZW term, as discussed below.

To develop our effective theory we introduce eq.~\eqref{eq:Sigma} into the ChPT+WZW Lagrangian in eqs.~\eqref{eq:L_ChPT} and~\eqref{eq:L_WZW}, starting with the ChPT part. We have the mass term structurally still the same as it was for the CSL case,
\begin{equation}
-\frac{f_{\pi}^{2}m_{\pi}^{2}}{4}\bigl(2-\Sigma-\Sigma^{\dagger}\bigr)=-f_{\pi}^{2}m_{\pi}^{2}(1- f \cos\alpha)\,.
\end{equation}
Next, we can determine the kinetic term. Using eq.~\eqref{eq:covariant} we can find for the covariant derivatives acting on the pion fields
\begin{align}
&D_{\mu}\Sigma =\notag\\
&\begin{pmatrix}(\partial_{\mu}f+if\partial_{\mu}\alpha)e^{i\alpha} & \Bigl(\frac{f}{\sqrt{1-f^{2}}}\partial_{\mu}f-\sqrt{1-f^{2}}[i\partial_{\mu}\phi+ieA_{\mu}]\Bigr)e^{i\phi}\\
\Bigl(\frac{-f}{\sqrt{1-f^{2}}}\partial_{\mu}f-\sqrt{1-f^{2}}[i\partial_{\mu}\phi+ieA_{\mu}]\Bigr)e^{-i\phi} & (\partial_{\mu}f-if\partial_{\mu}\alpha)e^{-i\alpha}
\end{pmatrix}\,,\\
&D_{\mu}\Sigma^{\dagger}  =\notag\\
&\begin{pmatrix}(\partial_{\mu}f-if\partial_{\mu}\alpha)e^{-i\alpha} & \Bigl(\frac{-f}{\sqrt{1-f^{2}}}\partial_{\mu}f+\sqrt{1-f^{2}}[i\partial_{\mu}\phi+ieA_{\mu}]\Bigr)e^{i\phi}\\
\Bigl(\frac{f}{\sqrt{1-f^{2}}}\partial_{\mu}f+\sqrt{1-f^{2}}[i\partial_{\mu}\phi+ieA_{\mu}]\Bigr)e^{-i\phi} & (\partial_{\mu}f+if\partial_{\mu}\alpha)e^{i\alpha}
\end{pmatrix}\,.
\end{align}
Using the above we can find for the kinetic term of the pions
\begin{equation}
\frac{f_{\pi}^{2}}{4}\mathrm{tr}\bigl(D_{\mu}\Sigma^{\dagger}D^{\mu}\Sigma\bigr) =\frac{f_{\pi}^{2}}{2}\Bigl[\frac{1}{1-f^{2}}\partial_{\mu}f\partial^{\mu}f+f^{2}\partial_{\mu}\alpha\partial^{\mu}\alpha+(1-f^{2})[\partial_{\mu}\phi+eA_{\mu}][\partial^{\mu}\phi+eA^{\mu}]\Bigr]\,.
\end{equation}
Then let us address the WZW term. First we have that
\begin{align}
L_{\mu} 
 & =\Bigl\{\frac{-i}{\sqrt{1-f^{2}}}\partial_{\mu}f\sin(\alpha+\phi)+if\sqrt{1-f^{2}}(\partial_{\mu}\phi-\partial_{\mu}\alpha)\cos(\alpha+\phi)\Bigl\}\tau_{1}\notag\\
 & \quad+\Bigl\{\frac{-i}{\sqrt{1-f^{2}}}\partial_{\mu}f\cos(\alpha+\phi)-if\sqrt{1-f^{2}}(\partial_{\mu}\phi-\partial_{\mu}\alpha)\sin(\alpha+\phi)\Bigl\}\tau_{2}\notag\\
 &\quad+\{-if^{2}\partial_{\mu}\alpha-i(1-f^{2})\partial_{\mu}\phi\}\tau_{3}\,,\\
R_{\mu} 
 & =\Bigl\{\frac{i}{\sqrt{1-f^{2}}}\partial_{\mu}f\sin(\alpha-\phi)+if\sqrt{1-f^{2}}(\partial_{\mu}\phi+\partial_{\mu}\alpha)\cos(\alpha-\phi)\Bigl\}\tau_{1}\notag\\
 & \quad+\Bigl\{\frac{-i}{\sqrt{1-f^{2}}}\partial_{\mu}f\cos(\alpha-\phi)+if\sqrt{1-f^{2}}(\partial_{\mu}\phi+\partial_{\mu}\alpha)\sin(\alpha-\phi)\Bigl\}\tau_{2}\notag\\
 &\quad+\{-if^{2}\partial_{\mu}\alpha+i(1-f^{2})\partial_{\mu}\phi\}\tau_{3}\,.
\end{align}
Then using the above we can determine for both terms in the WZW Lagrangian that
\begin{align}
 &\frac{\epsilon^{\mu\nu\alpha\beta}}{24\pi^{2}}\mathrm{tr}\bigl(L_{\nu}L_{\alpha}L_{\beta}\bigr)\notag\\
 &\quad=\frac{\epsilon^{\mu\nu\alpha\beta}}{12\pi^{2}}\mathrm{det}\begin{vmatrix}\frac{1}{\sqrt{1-f^{2}}}\partial_{\nu}f\,, & f\sqrt{1-f^{2}}(\partial_{\nu}\phi-\partial_{\nu}\alpha)\,, & f^{2}\partial_{\nu}\alpha+(1-f^{2})\partial_{\nu}\phi\\
\frac{1}{\sqrt{1-f^{2}}}\partial_{\alpha}f\,, & f\sqrt{1-f^{2}}(\partial_{\alpha}\phi-\partial_{\alpha}\alpha)\,, & f^{2}\partial_{\alpha}\alpha+(1-f^{2})\partial_{\alpha}\phi\\
\frac{1}{\sqrt{1-f^{2}}}\partial_{\beta}f\,, & f\sqrt{1-f^{2}}(\partial_{\beta}\phi-\partial_{\beta}\alpha)\,, & f^{2}\partial_{\beta}\alpha+(1-f^{2})\partial_{\beta}\phi
\end{vmatrix}\\
 & \quad=\frac{\epsilon^{\mu\nu\alpha\beta}}{2\pi^{2}}f\partial_{\nu}f\partial_{\alpha}\alpha\partial_{\beta}\phi\,,
\nonumber \\ & \frac{\epsilon^{\mu\nu\alpha\beta}}{24\pi^{2}}\mathrm{tr}\bigl(-3ie\partial_{\nu}[A_{\alpha}Q(L_{\beta}+R_{\beta})]\bigr)=-\frac{\epsilon^{\mu\nu\alpha\beta}}{4\pi^{2}}\partial_{\nu}\Bigl(eA_{\alpha}f^{2}\partial_{\beta}\alpha\Bigr)\,.
\end{align}
Gathering everything together, we finally find for both ChPT and WZW parts of the effective action
\begin{align}
\mathcal{L}_{\textrm{ChPT}} & =\frac{f_{\pi}^{2}}{2}\Bigl[\frac{1}{1-f^{2}}\partial_{\mu}f\partial^{\mu}f+f^{2}\partial_{\mu}\alpha\partial^{\mu}\alpha+(1-f^{2})[\partial_{\mu}\phi+eA_{\mu}][\partial^{\mu}\phi+eA^{\mu}]\Bigr]\notag\\
&\quad-f_{\pi}^{2}m_{\pi}^{2}(1- f \cos\alpha)\,,\label{eq:total_L1}\\
\mathcal{L}_{\textrm{WZW}} & =A_{\mu}^{B}\frac{\epsilon^{\mu\nu\alpha\beta}}{2\pi^{2}}\Bigl[f\partial_{\nu}f\partial_{\alpha}\alpha\partial_{\beta}\phi-\frac{1}{2}\partial_{\nu}\Bigl(eA_{\alpha}f^{2}\partial_{\beta}\alpha\Bigr)\Bigr]\,.\label{eq:total_L2}
\end{align}
From hereafter let us solely treat the case of a baryon chemical potential and take $A_\mu^B=\mu_B\delta_\mu^0$. With the effective Lagrangian at hand we are now ready to explore the dislocations' physics on the CSL. 

First let us show the exact electromagnetic current associated with the above  Lagrangian. Although we treat a background magnetic field in this work the Lagrangian as depicted above is valid for a dynamical gauge field as well. Thus the associated electromagnetic current is defined by minimizing w.r.t. the gauge field, and then setting the gauge to its background, i.e., 
\begin{align}
    j_{\rm em}^{\mu} & =\frac{\delta\mathcal{L}}{\delta A_{\mu}}\Bigg|_{A\to A_{\text{bg.}}}=ef_{\pi}^{2}(1-f^{2})(\partial^{\mu}\phi+eA^{\mu}_\text{bg.})\,.
    \label{eq:current_exact}
\end{align}
A few comments are in order. Because the gauge dependence in the WZW Lagrangian is a boundary term, we find no bulk electromagnetic current associated to it. We will however, explore later on as an extension to the CSL model how this can be modified by boundary terms. 
The current is reminiscent of Witten's supercurrent on superconducting strings, ref.~\cite{Witten:1984eb}, whose physics motivated the supercurrents discussed here. In the main analysis below, however, we treat the electromagnetic field as a prescribed background and do not include its dynamical backreaction. With the power counting specified in sec.~\ref{sec:csl}, the electromagnetic gauge coupling satisfies $e=\mathcal{O}(p)$ while $A_\mu=\mathcal{O}(p^0)$, so that the Maxwell term is already of $\mathcal{O}(p^2)$. Dynamical electromagnetism can therefore be included consistently at the same chiral order as the leading ChPT Lagrangian. The persistent current derived below is already present in the fixed-background theory and does not rely on electromagnetic backreaction. We include the Maxwell term explicitly in sec.~\ref{sec:Meissner} when discussing the Meissner response of the charged-pion core.
Let us also remark that an electromagnetic current in a ChPT was argued to vanish from competing bulk and boundary constituents in ref.~\cite{Fukushima:2018ohd}; however, the Lagrangian employed in their analysis necessary for such a cancellation includes a five-dimensional WZW term not considered here. 
We note, however, that the additional electromagnetic coupling
contained in the gauged WZW sector, proportional to
$eA_\mu j_B^\mu$, is of higher chiral order in this counting and
is not included in our leading-order current.

\section{Dislocation supercurrents}\label{sec:supercurrents}

Using the effective Lagrangian determined in eqs.~\eqref{eq:total_L1} and \eqref{eq:total_L2}, let us analyze each dislocation case, edge, screw, and circular edge, separately, and with unique coordinate systems for each. We begin with edge dislocation case.

\subsection{Edge dislocation}

\subsubsection{Effective Lagrangian on the pion core}

Let us begin with the edge dislocation, eq.~\eqref{eq:edgeTheta}. The overall strategy we employ is to construct an effective theory on the dislocation, and then minimize the energy functional over the charged phase given by $\phi$. Let us begin by writing down the portion of the effective action dependent on $\phi$. We can study an effective theory by integrating out the spatial d.o.f. on the dislocation surface. For the edge dislocation this is the $x$ and $z$ directions. Thus, let us examine the following effective Lagrangian from eqs.~\eqref{eq:total_L1} and~\eqref{eq:total_L2}:
\begin{equation}\label{eq:Lty_def}
\mathcal{L}_{\text{eff}}^{t,y}(\phi) = \int dxdz\Bigl\{\frac{f_{\pi}^{2}}{2}(1-f^{2})[\partial_{\mu}\phi\partial^{\mu}\phi+2\partial_{\mu}\phi eA^{\mu}]+\mu_{B}\frac{\epsilon^{0\nu\alpha \beta}}{2\pi^{2}}f\partial_{\nu}f\partial_{\alpha}\alpha\partial_{\beta}\phi\Bigr\}\,.
\end{equation}
We assume that the charged phase depends only on the coordinates along the dislocation worldsheet, $\phi=\phi(t,y)$, while the charged-pion amplitude is described by a localized radial profile $f=f(r)$ satisfying
\begin{equation}
f(0)=0,\qquad f(r)\to 1\quad (r\to\infty).
\end{equation}
It is useful to introduce the profile-dependent transverse integral
\begin{equation}
{\cal I}_{f}\equiv \int 
dxdz
\,(1-f^{2})
=2\pi\int_{0}^{\infty}dr\,r(1-f^{2}) .
\label{eq:profile-integral}
\end{equation}
For the background gauge $A^{\mu}=\delta_{2}^{\mu}Bx$, the gauge-dependent term vanishes after integration over the transverse plane. The WZW contribution, on the other hand, reduces to a boundary term in the radial profile. Using the cylindrical coordinates in eq.~\eqref{eq:edge_coor}, one finds
\begin{align}
\int 
dxdz
\,
f\left(\partial_{x}f\,\partial_{z}\alpha
-\partial_{z}f\,\partial_{x}\alpha\right)
&=
\int_{0}^{\infty}dr\,f\partial_{r}f
\int_{0}^{2\pi}d\theta\,\partial_{\theta}\alpha
\nonumber\\
&=
\frac{1}{2}\left[f^{2}(\infty)-f^{2}(0)\right](2\pi n)
=\pi n .
\end{align}
where the single-valued CSL contribution to $\alpha$ does not contribute, while the dislocation part carries the winding $n$. Therefore eq.~\eqref{eq:Lty_def} reduces, for an arbitrary localized profile, to
\begin{equation}
\mathcal{L}_{\mathrm{eff}}^{t,y}(\phi)
=
\frac{f_{\pi}^{2}{\cal I}_{f}}{2}
\left[(\partial_{0}\phi)^{2}-(\partial_{y}\phi)^{2}\right]
+
\frac{\mu_{B}n}{2\pi}\partial_{y}\phi .
\label{eq:L_ty_f}
\end{equation}
An important point is that the coefficient of the WZW term is independent of the detailed core profile and depends only on the boundary values $f(0)=0$ and $f(\infty)=1$.

We next find the equation of motion for $\phi$ in the reduced dimensional effective action. We find it is just the (1+1)-dimensional plane wave equation:
\begin{equation}
(\partial_{0}^{2}-\partial_{y}^{2})\phi =0\,,
\end{equation}
and since the contributions from the magnetic field canceled out in the effective action we see no contributions in the e.o.m. Let us evaluate for the most general solution which is given in the form of d'Alembert's formula as a sum over right and left moving 1+1 waves
\begin{equation}
    \label{eq:FG}
    \phi(t,y)=F(y-t)+G(y+t)\,,
\end{equation}
where the functions $F$ and $G$ are at least twice differentiable. To determine the dominant form of $F$ and $G$ we next study the effective Hamiltonian and its ground state under the input of the classical $\phi(t,y)$ above.

\subsubsection{Effective Hamiltonian and ground state}

The effective Hamiltonian corresponding to eq.~\eqref{eq:L_ty_f} is
\begin{equation}
\mathcal{H}_{\mathrm{eff}}^{t,y}
=
\frac{f_{\pi}^{2}{\cal I}_{f}}{2}
\left[(\partial_{0}\phi)^{2}+(\partial_{y}\phi)^{2}\right]
-
\frac{\mu_{B}n}{2\pi}\partial_{y}\phi .
\end{equation}
Minimization of the Hamiltonian gives a static ground-state phase gradient
\begin{equation}
\partial_{y}\phi_{\rm min}
=
\frac{\mu_{B}n}{2\pi f_{\pi}^{2}{\cal I}_{f}},
\label{eq:phi_min}
\end{equation}
or equivalently
\begin{equation}
\phi_{\rm min}(t,y)
=
\frac{\mu_{B}n}{2\pi f_{\pi}^{2}{\cal I}_{f}}\,y
+\text{constant}.
\end{equation}
Thus the preferred phase gradient depends on the detailed transverse profile through ${\cal I}_{f}$. The corresponding minimum of the effective Hamiltonian is
\begin{equation}
\mathcal{H}_{\mathrm{eff}}^{t,y}
\geq
-\frac{\mu_{B}^{2}n^{2}}
{8\pi^{2}f_{\pi}^{2}{\cal I}_{f}}.
\end{equation}

\subsubsection{Supercurrent}
The integrated electromagnetic current along the edge dislocation follows from eq.~\eqref{eq:current_exact}:
\begin{equation}
j_{em}^{(t,y)\mu}
=
\int 
dxdz
\,j_{\rm em}^{\mu}
=
e f_{\pi}^{2}{\cal I}_{f}\,\partial^{\mu}\phi .
\end{equation}
Using the ground-state phase gradient in eq.~\eqref{eq:phi_min}, we obtain
\begin{equation}
j_{\rm em}^{(t,y)\mu}
=
-e\frac{\mu_{B}n}{2\pi}\delta_{y}^{\mu}.
\label{eq:edge_supercurrent}
\end{equation}
Although both the effective stiffness and the ground-state phase gradient depend on the transverse core profile, their profile dependence cancels in the integrated current. The resulting persistent current is therefore universal within the present effective theory:
\begin{equation}
\left|j_{\rm em}^{(t,y)}\right|
=
\frac{e\mu_{B}|n|}{2\pi},
\end{equation}
independent of the detailed shape and width of the charged-pion core, provided that the profile interpolates between $f(0)=0$ and $f(\infty)=1$.

The supercurrent lies entirely along the dislocation and flows without an applied electric field. Its universal value is in agreement with the anomaly-induced current along an axial vortex found in ref.~\cite{Son:2004tq}.

Concurrent to the electromagnetic current lies a one-dimensional baryon density along the charged-pion core and dislocation. From the WZW term in eq.~\eqref{eq:L_ty_f}, the baryon-number density along the edge dislocation is
\begin{equation}
\rho_{B}^{(1{\rm d})}
=
\frac{n}{2\pi}\partial_y\phi .
\end{equation}
For the ground-state phase gradient in eq.~\eqref{eq:phi_min}, this becomes
\begin{equation}
\rho_{B}^{(1{\rm d})}
=
\frac{\mu_B n^2}{4\pi^2 f_\pi^2{\cal I}_f}.
\end{equation}
A $2\pi$ winding of the charged phase occurs over the characteristic length
\begin{equation}
\Delta y
=
\frac{2\pi}{|\partial_y\phi_{\rm min}|}
=
\frac{4\pi^2 f_\pi^2{\cal I}_f}{\mu_B|n|}.
\end{equation}
Integrating the baryon density over this interval gives, up to the orientation convention,
\begin{equation}
|N_B|=|n|.
\label{eq:NBn}
\end{equation}
Thus, although both the local phase gradient and the baryon density depend on the transverse profile, the baryon number associated with one full rotation of the charged phase is fixed by the dislocation winding.

\subsubsection{Meissner effect in the charged pion core
}
\label{sec:Meissner}

We saw above that the neutral-pion string at the core of the edge dislocation supports a superconducting current. A characteristic consequence of superconductivity is magnetic-field screening, namely the Meissner effect. We therefore expect the charged-pion core of the dislocation to exhibit analogous screening behavior. However, because the above analysis is done for a fixed background field, the fundamentally dynamical screening effect cannot be seen.

For the explicit discussion of electromagnetic screening below, we now adopt the simple core profile
\begin{equation}
f(r)=
\begin{cases}
m_{\pi}r, & r\leq m_{\pi}^{-1},\\
1, & r>m_{\pi}^{-1},
\end{cases}
\label{eq:profile_edge}
\end{equation}
for which
\begin{equation}
{\cal I}_{f}=\frac{\pi}{2m_{\pi}^{2}}.
\end{equation}
We emphasize that this specific choice was not required for the universal integrated current derived above.

To study this screening effect, we now supplement the background electromagnetic field with a dynamical gauge field. More concretely, here, let us take our effective Lagrangian given in eq.~\eqref{eq:total_L1} and~\eqref{eq:total_L2} with $A_\mu(x)\to A_\mu(x)+a_\mu(x)$, and let us also include a Maxwell term into the Lagrangian with $-(1/4)f_{\mu\nu}f^{\mu\nu}$, where $f_{\mu\nu}=\partial_\mu a_\nu-\partial_\nu a_\mu$ is the dynamical electromagnetic field strength. 
The inhomogeneous Maxwell equation can then be decomposed into a background part, which does not affect the discussion below, and a dynamical part. The latter reads
\begin{equation}
    \partial_\mu f^{\mu\nu}= ef_\pi^2(1-f^2)(\partial^\nu\phi+ea^\nu)\,.
\end{equation}
Next we apply the equation for the edge-dislocation supercurrent, eq.~\eqref{eq:edge_supercurrent}, and our ansatz for the charged-pion core given in eq.~\eqref{eq:profile_edge}.
The first thing we notice is that the supercurrent, $j_{\rm em}^{(t,y)\mu}\propto \partial^\mu \phi$, is a constant, and therefore may be absorbed into the dynamical gauge as $\partial^\mu\phi + ea^\mu\to ea^\mu$. But moreover the constant will not appear in the dynamical gauge field strengths. Therefore we find
\begin{equation}\label{eq:Proca}
    \partial_\mu f^{\mu\nu}=m_\gamma^2(x)a^\nu\,,
\end{equation}
where $m_\gamma^2(x) \coloneqq e^2f_\pi^2(1-f^2)$. From the above we can see since the current is now fully proportional to the gauge field it appears as a generalized London equation~\cite{Meissner:1933ela} 
with a position-dependent London penetration depth $\lambda(x)=m_\gamma^{-1}(x)$.

To more carefully analyze the Meissner effect let us look at the spatial gauge field of the Proca-like equation in eq.~\eqref{eq:Proca}, then the superconducting current reads ${\bm j}_s=-m^2_\gamma(x) {\bm A}$. Then it immediately follows that $\partial_0 {\bm j}_s=m^2_\gamma(x) {\bm E}$ and for the second generalized London equation that $\nabla\times {\bm j}_s=-m^2_\gamma(x) {\bm B-\nabla m^2_\gamma(x) \times{\bm A}}$. At this point to gain a better sense of the underlying physics let us simplify the core to take on a constant and average value of $m^2_\gamma(x)\to \bar{m}^2_\gamma=e^2f_\pi^2/2 $. Then one may find the standard equation $\nabla^2{\bm B}=\bar{m}^2_\gamma {\bm B}$, with characteristic screening behavior where ${\bm B}=\exp(-\bar{m}_\gamma x)$. Further, if we take as a boundary condition the homogeneous strong magnetic field outside of the superconducting core, the characteristic picture of the Meissner effect screening the magnetic field holds as expected. 
The full Proca equation in eq.~\eqref{eq:Proca} can be solved analytically in terms of confluent hypergeometric functions within the core, but this does not provide further physical insight for the present discussion. Qualitatively, the screening associated with $m_\gamma^2(x)$ is weakest near the surface of the core and strongest near its center, in contrast to the uniform screening obtained in the approximation $m_\gamma^2(x)\to\bar m_\gamma^2$.

\subsection{Screw dislocations}

Here we move onto the case of screw dislocations defined by the ansatz given in eq.~\eqref{eq:screwTheta}. Many of the steps outlined here are similar to those of the edge dislocation. Again here we treat an effective theory, but now integrating out the coordinates $x$ and $y$ in the plane of the screw dislocation. Thus we take for our effective Lagrangian here
\begin{equation}\label{eq:Ltz_def}
\mathcal{L}_{\text{eff}}^{t,z}(\phi) = \int dxdy\Bigl\{\frac{f_{\pi}^{2}}{2}(1-f^{2})[\partial_{\mu}\phi\partial^{\mu}\phi+2\partial_{\mu}\phi eA^{\mu}]+\mu_{B}\frac{\epsilon^{0\nu\alpha \beta}}{2\pi^{2}}f\partial_{\nu}f\partial_{\alpha}\alpha\partial_{\beta}\phi\Bigr\}\,.
\end{equation}
As in the edge-dislocation case, we restrict the charged phase to the worldsheet coordinate,
$\phi=\phi(t,z)$, and take a localized radial profile $f=f(\rho)$ satisfying
\begin{equation}
f(0)=0,\qquad f(\rho)\to1\quad(\rho\to\infty).
\end{equation}
Introducing
\begin{equation}
{\cal I}_f
=
\int 
dx dy
\,(1-f^2)
=
2\pi\int_0^\infty d\rho\,\rho(1-f^2),
\end{equation}
the same argument as for the edge dislocation applies with $r\to\rho$ and $y\to z$. In particular, the WZW contribution depends only on the boundary values of the profile and yields
\begin{equation}
{\cal L}_{\rm eff}^{t,z}(\phi)
=
\frac{f_\pi^2{\cal I}_f}{2}
\left[(\partial_0\phi)^2-(\partial_z\phi)^2\right]
+
\frac{\mu_B n}{2\pi}\partial_z\phi .
\end{equation}
The minimum-energy configuration is therefore
\begin{equation}
\partial_z\phi_{\rm min}
=
\frac{\mu_B n}{2\pi f_\pi^2{\cal I}_f},
\end{equation}
and the integrated electromagnetic current becomes
\begin{equation}
j_{\rm em}^{(t,z)\mu}
=
e f_\pi^2{\cal I}_f\,\partial^\mu\phi
=
-e\frac{\mu_B n}{2\pi}\delta_z^\mu .
\label{eq:screw_supercurrent}
\end{equation}
Thus the screw-dislocation current has the same universal magnitude as the edge-dislocation current in eq.~\eqref{eq:edge_supercurrent}, independently of the detailed core profile.

Likewise, the one-dimensional baryon density is
\begin{equation}
\rho_B^{(1{\rm d})}
=
\frac{n}{2\pi}\partial_z\phi ,
\end{equation}
so that one full $2\pi$ rotation of the charged phase carries
\begin{equation}
|N_B|=|n|.
\end{equation}

\subsection{Circular edge dislocation}
\subsubsection{Effective Lagrangian on the pion core}

Last, we examine the case of a circular edge dislocation, eq.~\eqref{eq:ringTheta}, which we will find shares some similar features compared to the edge and screw dislocations, but due to finite size effects has differences dependent on the magnetic field and geometry of the dislocation. We remark, however, that one can twist the edge dislocation from the straight line to the closed loop to form the circular edge dislocation. 

To begin, here, let us first constrict the argument of the charged phase, as done before for the edge and screw cases, so that one has $\phi\to\phi(t,\vartheta)$. And also, we will take for our profile function a core along the toroidal coordinate, whose major radius corresponds to that of the circular edge dislocation,
\begin{equation}\label{eq:profile_ring}
    f(\boldsymbol{x})=f(\rho_{\perp})=\begin{cases}
    m_{\pi}\rho_{\perp}\,, & \rho_{\perp}\leq m_{\pi}^{-1}\\
    1\,, & \rho_{\perp}>m_{\pi}^{-1}
\end{cases}\,.
\end{equation}

Then let us first analyze as before the charged phase, $\phi$, equation of motion. Here the effective action is defined by integrating out $\rho$ and $z$, from the cylindrical coordinates: $x=\rho\cos\vartheta$ and $y=\rho\sin\vartheta$. The effective action becomes
\begin{align}
    \mathcal{L}_{\text{eff}}^{t\vartheta}(\phi)&=\int d\rho dz\Bigl\{\frac{f_{\pi}^{2}}{2}(1-f^{2})\rho[(\partial_{0}\phi)^{2} -\rho^{-2}(\partial_{\vartheta}\phi)^{2}+2\cos^{2}\vartheta\partial_{\vartheta}\phi eB]\notag\\
    &\quad+\mu_{B}\frac{1}{2\pi^{2}}[f\partial_{z}f\partial_{\rho}\alpha-f\partial_{\rho}f\partial_{z}\alpha]\partial_{\vartheta}\phi\Bigr\}\,,
\end{align}
where we have used that $\varepsilon^{0\rho\vartheta z}=1$. At this point let us comment on why we wouldn't expect a charged phase in the $\rho$ direction along with a supercurrent. This is because a $\partial_\rho\phi$ term does not exist for the WZW term, since neither $f$ nor $\alpha$ have $\vartheta$ dependence. Therefore one would find that $\partial_\rho\phi=eA_\rho$ as a minimization condition, which would also negate a supercurrent according to eq.~\eqref{eq:current_exact}.

As a further simplification we convert to the toroidal coordinates in eq.~\eqref{eq:ring_coor}. For reference we also have that $\partial_{\rho}=\cos\beta\partial_{\rho_{\perp}}-\rho_{\perp}^{-1}\sin\beta\partial_{\beta}$ and $\partial_{z}=\sin\beta\partial_{\rho_{\perp}}+\rho_{\perp}^{-1}\cos\beta\partial_{\beta}$. Then the effective Lagrangian further simplifies to
\begin{align}
    \mathcal{L}_{\text{eff}}^{t\vartheta}(\phi) & =\frac{f_{\pi}^{2}\pi R}{4m_{\pi}^{2}}(\partial_{0}\phi)^{2}+\frac{f_{\pi}^{2}\pi eBR}{2m_{\pi}^{2}}\cos^{2}\vartheta\partial_{\vartheta}\phi-\frac{\mu_{B}n}{2\pi}\partial_{\vartheta}\phi\notag\\
    &\quad -\frac{f_{\pi}^{2}}{2}\int_{0}^{m_{\pi}^{-1}}\!d\rho_{\perp}\int_{0}^{2\pi}\!d\beta\frac{\rho_{\perp}-m_{\pi}^{2}\rho_{\perp}^{3}}{\rho_{\perp}\cos\beta+R}(\partial_{\vartheta}\phi)^{2}\,,
\end{align}
where we can see that the CSL contributions drop out once integrating
over $\beta$. Let us analyze the following integral appearing with
the $(\partial_{\vartheta}\phi)^{2}$ term:
\begin{equation}
    \mathcal{R} =\frac{2m_{\pi}^{2}}{\pi R}\int_{0}^{m_{\pi}^{-1}}d\rho_{\perp}\int_{0}^{2\pi}d\beta\frac{\rho_{\perp}-m_{\pi}^{2}\rho_{\perp}^{3}}{\rho_{\perp}\cos\beta+R}\,.
\end{equation}
And let us evaluate the $\beta$ integral, namely the part containing
\begin{equation}
    \int_{0}^{2\pi}d\beta\frac{1}{\rho_{\perp}\cos\beta+R}=\frac{2\pi}{\sqrt{R^{2}-\rho_{\perp}^{2}}}\,.
\end{equation}
This solution requires that $R>\rho_{\perp}$, but given the constraint
of $\rho_{\perp}\leq m_{\pi}^{-1}$, 
our toroidal-core approximation therefore requires
\begin{equation}
    R>m_{\pi}^{-1}\,.
\end{equation}
Then we
can carry out the $\rho_{\perp}$ integration to finally find:
\begin{equation}\label{eq:R}
    \mathcal{R}=4m_\pi^2-\frac{8}{3}m_\pi^4R^2+\frac{8m_\pi}{3R}\Bigl(m_\pi^2R^2-1\Bigr)^{3/2}\,.
\end{equation}
We finally find that the effective Lagrangian becomes
\begin{equation}\label{eq:Leff_vartheta}
\mathcal{L}_{\text{eff}}^{t\vartheta}(\phi) =\frac{f_{\pi}^{2}\pi R}{4m_{\pi}^{2}}\Bigl[(\partial_{0}\phi)^{2}-\mathcal{R}(\partial_{\vartheta}\phi)^{2}+2eB\cos^{2}\vartheta\partial_{\vartheta}\phi\Bigr]-\frac{\mu_{B}n}{2\pi}\partial_{\vartheta}\phi\,.
\end{equation}
We can determine the e.o.m. in $\phi$ as the following:
\begin{equation}
    \partial_{0}^{2}\phi-\mathcal{R}\partial_{\vartheta}^{2}\phi-2eB\cos\vartheta\sin\vartheta=0\,,
\end{equation}
which we can see has an additional driving term into the (1+1)-dimensional plane wave equation of motion. Its general solution reads
\begin{equation}\label{eq:classical_ring}
    \phi(t,\vartheta)=F(\mathcal{R}^{-1/2}\vartheta-t)+G(\mathcal{R}^{-1/2}\vartheta+t)+\frac{eB}{4\mathcal{R}}\sin(2\vartheta)\,.
\end{equation}

\subsubsection{Effective Hamiltonian and winding sectors}

The general solution above must be supplemented by the compactness of the charged-pion phase. Since the circular edge is a closed loop, the phase belongs to an integer winding sector,
\begin{equation}
 \varphi(t,\vartheta+2\pi)-\varphi(t,\vartheta)
 =2\pi N,
 \qquad
 N\in\mathbb Z .
 \label{eq:circular-winding}
\end{equation}
Thus, unlike for the straight edge and screw dislocations, the coefficient of the term linear in $\vartheta$ cannot be varied continuously when determining the ground state.

For convenience, we define
\begin{equation}
 {\cal K}_R\equiv \frac{\pi f_\pi^2 R}{4m_\pi^2}.
 \label{eq:circular-KR}
\end{equation}
The effective Hamiltonian corresponding to the Lagrangian above is then
\begin{equation}
 {\cal H}_{\rm eff}^{t\vartheta}
 =
 {\cal K}_R
 \left[
 (\partial_0\varphi)^2
 +{\cal R}(\partial_\vartheta\varphi)^2
 -2eB\cos^2\vartheta\,\partial_\vartheta\varphi
 \right]
 +\frac{\mu_B n}{2\pi}\partial_\vartheta\varphi .
 \label{eq:circular-H-fixedN}
\end{equation}
For fixed $N$, the last term integrates to a constant,
\begin{equation}
 \int_0^{2\pi}d\vartheta\,
 \frac{\mu_B n}{2\pi}\partial_\vartheta\varphi
 =
 \mu_B nN ,
 \label{eq:circular-WZW-fixedN}
\end{equation}
and therefore does not modify the local minimization of the phase profile within a given winding sector.

The static solution minimizing the Hamiltonian in the sector $N$ is
\begin{equation}
 \varphi_N(\vartheta)
 =
 N\vartheta
 +\frac{eB}{4{\cal R}}\sin(2\vartheta)
 +\varphi_0 ,
 \label{eq:circular-profile-N}
\end{equation}
where $\varphi_0$ is a constant. This solution satisfies both the equation of motion and the winding condition in eq.~\eqref{eq:circular-winding}.

Substituting eq.~\eqref{eq:circular-profile-N} into the Hamiltonian and integrating over $\vartheta$, we obtain the contribution of the charged phase to the grand potential in the $N$-th winding sector,
\begin{equation}
 \Omega_N^{(\varphi)}(R)
 =
 C_R
 \left[
 N-\nu_B(R)
 \right]^2
 +\mu_B nN
 +\Omega_0(R,B),
 \label{eq:circular-grand-potential}
\end{equation}
where
\begin{equation}
 C_R
 =
 \frac{\pi^2 f_\pi^2 R{\cal R}}{2m_\pi^2},
 \qquad
 \nu_B(R)
 =
 \frac{eB}{2{\cal R}},
 \qquad
 \Omega_0(R,B)
 =
 -\frac{3\pi^2 f_\pi^2 R(eB)^2}
 {16m_\pi^2{\cal R}} .
 \label{eq:circular-definitions}
\end{equation}
The term $\Omega_0(R,B)$ is independent of $N$. The sign of the baryon number associated with the term linear in $\mu_B$ depends on the orientation convention for the two windings. In the convention implicit in eq.~\eqref{eq:circular-grand-potential}, one may write $N_B=-nN$, so that the last $N$-dependent term is equivalently $-\mu_B N_B$. Independently of this convention,
\begin{equation}
 |N_B|=|nN|.
 \label{eq:circular-baryon-number}
\end{equation}

Since $\Omega_0(R,B)$ is independent of the winding number $N$, it does not affect the selection of the preferred winding sector at fixed radius $R$. We therefore omit this common term when minimizing over $N$, while it must be retained when the radius $R$ itself is varied. Accordingly, for a fixed $R$, the preferred winding number $N$ is the integer that minimizes
\begin{equation}
C_R\left[N-\nu_B(R)\right]^2+\mu_B nN .
\label{eq:circular-winding-minimization}
\end{equation}
It is useful to define the effective preferred winding
\begin{equation}
\nu_{\rm eff}(R)
\equiv
\nu_B(R)-\frac{\mu_B n}{2C_R}.
\label{eq:circular-nueff}
\end{equation}
Then eq.~\eqref{eq:circular-winding-minimization} can be written, up to an $N$-independent term, as
\begin{equation}
C_R\left[N-\nu_{\rm eff}(R)\right]^2 .
\label{eq:circular-winding-square}
\end{equation}
Therefore, the preferred winding number is the integer closest to $\nu_{\rm eff}(R)$. Adjacent winding sectors $N$ and $N+1$ become degenerate when
\begin{equation}
\nu_{\rm eff}(R)=N+\frac{1}{2}.
\label{eq:circular-branch-crossing}
\end{equation}

The relation between $\nu_B(R)$ and the magnetic flux becomes particularly transparent in the large-$R$ limit. Denoting by $\Phi_B$ the magnetic flux of the external field through the surface enclosed by the circular dislocation loop, we have
\begin{equation}
\Phi_B
=
\int_{S_R}\mathbf{B}\cdot d\mathbf{S}
=
\pi R^2 B ,
\label{eq:circular-magnetic-flux}
\end{equation}
for a uniform magnetic field perpendicular to the plane of the loop. Using ${\cal R}\to R^{-2}$ for $R\to\infty$, we then obtain
\begin{equation}
\nu_B(R)
\longrightarrow
\frac{eBR^2}{2}
=
\frac{e\Phi_B}{2\pi}.
\label{eq:circular-flux}
\end{equation}
Thus the winding-sector contribution takes the familiar form
\begin{equation}
 \Omega_N^{(\varphi)}
 \simeq
 C_R
 \left(
 N-\frac{e\Phi_B}{2\pi}
 \right)^2
 -\mu_B N_B
 +\Omega_0 ,
 \qquad
 R\to\infty ,
 \label{eq:circular-LP}
\end{equation}
up to the orientation convention for $N_B$. In particular, the center of the $N$-th branch satisfies
\begin{equation}
 e\Phi_B=2\pi N .
 \label{eq:circular-flux-quantization}
\end{equation}
This reproduces the magnetic-flux quantization condition for a superconducting pion string
discussed in ref.~\cite{Son:2007ny}, and is closely related to the flux--area relation for a superconducting
domain-wall Skyrmion in ref.~\cite{Eto:2025fkt}.

\begin{figure}[t]
  \centering
  \includegraphics[width=\textwidth]{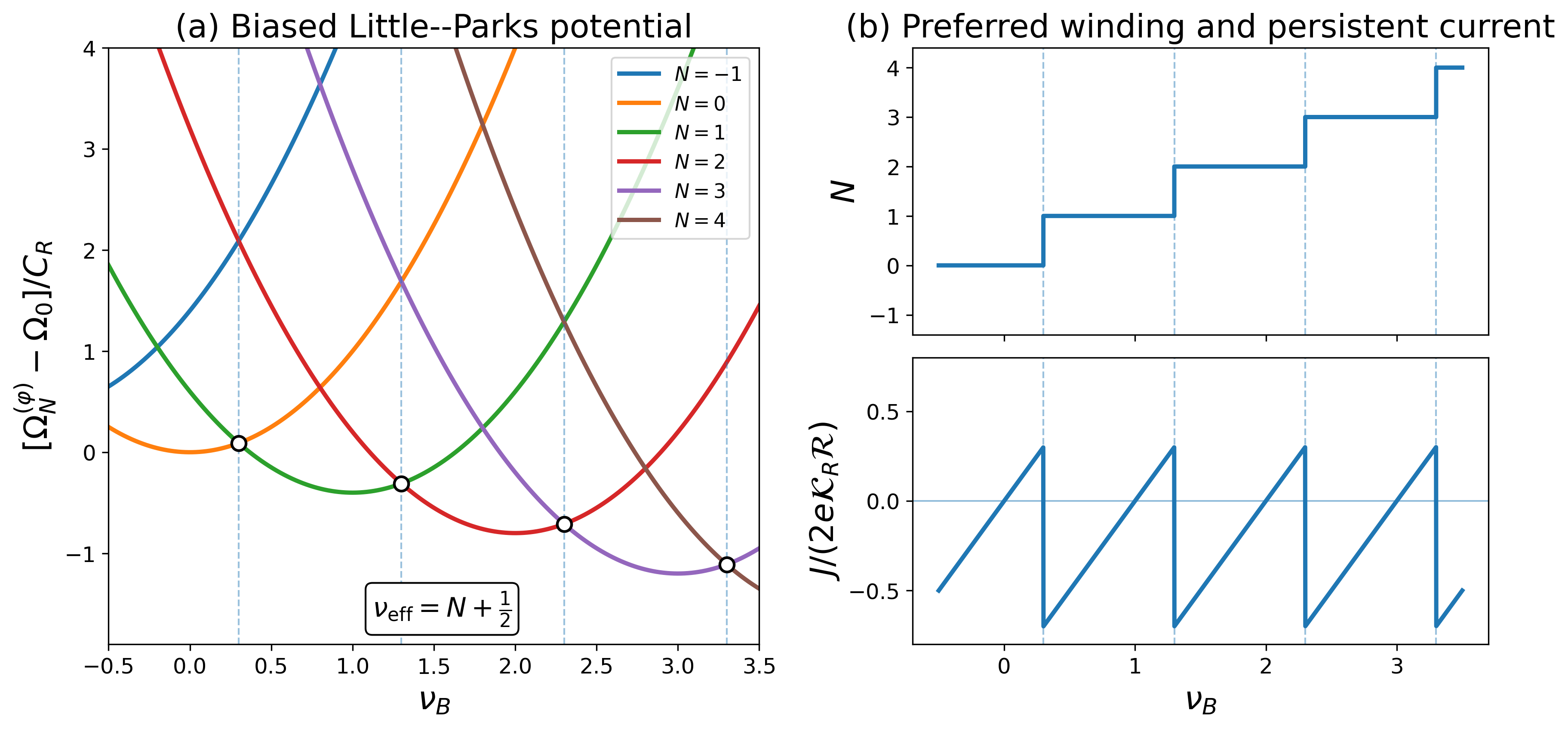}
\caption{
Biased Little--Parks structure of the circular edge dislocation.
(a) Grand-potential branches for different integer winding sectors $N$,
as given in eq.~\eqref{eq:circular-grand-potential}.
For illustration, we choose $\mu_B>0$ and the dislocation orientation
$n<0$. With the convention $N_B=-nN$ associated with
eq.~\eqref{eq:circular-baryon-number}, positive $N$ therefore corresponds
to positive baryon number, and the WZW contribution $-\mu_B N_B$ lowers
the positive-$N$ branches.
The open circles indicate the degeneracy points of neighboring winding
sectors, determined by eq.~\eqref{eq:circular-branch-crossing}, at which
a phase slip can occur.
(b) Preferred integer winding $N$ and the corresponding circulating current.
The current in each fixed winding sector is given by
eq.~\eqref{eq:circular-current-N} and vanishes at the center of the
corresponding branch according to eq.~\eqref{eq:circular-zero-current}.
These zero-current points are, in general, distinct from the
branch-crossing points in eq.~\eqref{eq:circular-branch-crossing}.
As the preferred winding changes according to
eq.~\eqref{eq:circular-phase-slip}, the current exhibits the characteristic
sawtooth persistent-current behavior of a superconducting ring.
In the large-$R$ limit, the relation between $\nu_B(R)$ and the enclosed
magnetic flux is given by eq.~\eqref{eq:circular-flux}.
Since the winding sector carries baryon number according to
eq.~\eqref{eq:circular-baryon-number}, each phase slip changes the baryon
number by the amount in eq.~\eqref{eq:circular-baryon-slip}.
}
\label{fig:biased-little-parks}
\end{figure}

Equation~\eqref{eq:circular-LP} exhibits a Little--Parks-type winding-sector structure
\cite{Little:1962}. The magne\-tic flux controls the relative kinetic energies of the integer
winding sectors, while the WZW term at finite $\mu_B$ biases them linearly through their baryon number. 
Similar winding-sector crossings and phase slips occur in superconducting rings threaded by magnetic flux \cite{Yoshii:2015FFLORing}. The present system has the additional feature that the winding sector itself carries baryon number.
The resulting biased Little--Parks structure is illustrated in
fig.~\ref{fig:biased-little-parks}.

\subsubsection{Supercurrent and phase slips}

We now evaluate the electromagnetic current in a fixed winding sector. Integrating the current density in eq.~(\ref{eq:current_exact}) over the transverse coordinates and substituting eq.~\eqref{eq:circular-profile-N}, the $\vartheta$-dependent part induced by the external gauge field is canceled by the sinusoidal term in $\varphi_N$. The remaining circulating current is
\begin{equation}
 J_N^\mu
 =
 -2e{\cal K}_R{\cal R}
 \left[
 N-\nu_B(R)
 \right]
 \delta^\mu_{\vartheta}.
 \label{eq:circular-current-N}
\end{equation}
Thus, within a fixed integer winding sector $N$, the current vanishes only when the continuous parameter $\nu_B(R)$ happens to coincide with that integer,
\begin{equation}
N=\nu_B(R).
\label{eq:circular-zero-current}
\end{equation}
This condition specifies the zero-current center of the $N$-th winding branch; it is not, in general, a condition that the system must satisfy. For generic values of $B$ and $R$, $\nu_B(R)$ is not an integer and a persistent current therefore remains. In the large-$R$ limit, eq.~\eqref{eq:circular-zero-current} reduces to the flux-quantization condition in eq.~\eqref{eq:circular-flux-quantization}.

For comparison with the result obtained by unconstrained minimization, suppose momentarily that $N$ were treated as a continuous variable. Minimizing eq.~\eqref{eq:circular-grand-potential} would give
\begin{equation}
 N_{\rm cont}
 =
 \nu_B(R)-\frac{\mu_B n}{2C_R}.
 \label{eq:circular-Ncont}
\end{equation}
Substitution into eq.~\eqref{eq:circular-current-N} yields
\begin{equation}
 J_{\rm cont}^\mu
 =
 \frac{e\mu_B n}{2\pi}
 \delta^\mu_{\vartheta},
 \label{eq:circular-current-cont}
\end{equation}
which reproduces the result of the continuous minimization. Compactness therefore does not invalidate that result as a continuous approximation; rather, it resolves it into discrete winding branches.
This also clarifies the relation to the current on an infinitely long straight dislocation. Locally, a sufficiently large circular dislocation has the same core structure as a straight one, but the circulating current is not determined by this local structure alone. On the closed loop, the compact phase is subject to the global winding condition in eq.~\eqref{eq:circular-winding}, so that different integer winding sectors can support currents of either sign according to eq.~\eqref{eq:circular-current-N}. For the energetically preferred winding sector, however, the integer $N$ approaches the continuous optimum in eq.~\eqref{eq:circular-Ncont} as $R$ becomes large. Consequently, the discreteness correction vanishes in the large-$R$ limit, and the circulating current approaches the straight-dislocation result in eq.~\eqref{eq:circular-current-cont}. 
More explicitly, writing the preferred integer as $N=\nu_{\rm eff}(R)+\epsilon_R$ with $|\epsilon_R|\leq 1/2$, the deviation of the circulating current from eq.~\eqref{eq:circular-current-cont} is proportional to $C_R\epsilon_R$ and therefore vanishes as $C_R\sim R^{-1}$ for $R\to\infty$.
Thus the apparent difference between the straight and circular cases is a global finite-size effect associated with phase quantization, rather than a difference in the local dislocation-core physics.

As $B$, $\mu_B$, or $R$ is varied, the preferred integer $N$ can change when two neighboring branches cross. The transition
\begin{equation}
 N\longrightarrow N\pm1
 \label{eq:circular-phase-slip}
\end{equation}
is a phase slip of the charged-pion condensate and produces a discontinuous change of the circulating current. Since the baryon number satisfies eq.~\eqref{eq:circular-baryon-number}, such a phase slip simultaneously changes the baryon number by
\begin{equation}
 |\Delta N_B|=|n|.
 \label{eq:circular-baryon-slip}
\end{equation}
The circular QCD dislocation therefore realizes an anomaly-biased Little--Parks-type system. In particular, the branch-dependent current in eq.~\eqref{eq:circular-current-N} is the direct analogue of the persistent current in a superconducting ring threaded by magnetic flux: within each integer winding sector, the current is proportional to the mismatch between the phase winding and the enclosed magnetic flux, and it jumps discontinuously when the preferred winding changes by a phase slip \cite{Yoshii:2015FFLORing}. The essential new feature here is the WZW-induced linear bias among the winding sectors at finite $\mu_B$. Moreover, because the winding number also carries baryon number through $|N_B|=|nN|$, a phase slip of the superconducting core is simultaneously a transition between baryon-number sectors.

\section{Topology in the chiral limit}
\label{sec:chiral_limit}

The massive CSL studied in the preceding sections possesses an independent compact translational phason, and its dislocations carry the integer Burgers charge in eq.~\eqref{eq:dislocation_winding}. In the chiral limit, the nature of this topology changes. At nonzero pion mass, the relevant compact $S^{1}$ arises from the periodic translational order of the CSL. In the chiral limit, the explicit breaking of U$(1)_{A}^{\tau^{3}}$ by the pion mass disappears, so that U$(1)_{A}^{\tau^{3}}$ becomes an exact symmetry, while translations are locked to axial rotations. The independent translational phason therefore ceases to exist as a separate collective coordinate, but a compact translation--axial-locked U$(1)$ ground-state orbit remains.

\subsection{Translation--chiral locking and topological protection}
\label{sec:translation_chiral_locking}

Throughout this subsection, we restrict ourselves to the CSL side of the transition to the DWSk phase. In the chiral limit, the transition line is given by~\cite{Copinger:2026col}
\begin{equation}
 \mu_B^{\rm c}
 =
 \sqrt{\frac{8\pi^4 f_\pi^4}{eB}},
 \qquad
 \text{or equivalently}
 \qquad
 eB_{\rm c}
 =
 \frac{8\pi^4 f_\pi^4}{\mu_B^2}.
 \label{eq:DWSk_transition_chiral_limit}
\end{equation}
We therefore consider the region $eB<eB_{\rm c}$, in which the chiral spiral remains the ground state.

In the chiral limit, the neutral CSL reduces to the uniform chiral
spiral
\begin{equation}
 \Sigma_{0}(z)
 =
 \exp(iqz\tau_{3}),
 \qquad
 q=\frac{eB\mu_{B}}{4\pi^{2}f_{\pi}^{2}},
 \qquad
 \ell=\frac{2\pi}{q}.
 \label{eq:chiral_spiral}
\end{equation}
An important point is that the external magnetic field explicitly
reduces the chiral symmetry of massless two-flavor QCD to
\begin{equation}
 {\rm U}(1)_{V}^{\tau^{3}}\times {\rm U}(1)_{A}^{\tau^{3}},
 \label{eq:magnetic_chiral_symmetry}
\end{equation}
where the axial factor is spontaneously broken by the chiral
condensate, while U$(1)_{V}^{\tau^{3}}$ remains unbroken
\cite{Sogabe:2019symmetry}.  The corresponding internal ground-state
orbit is therefore the neutral-pion circle,
\begin{equation}
 \mathcal{M}_{\pi^{0}}
 \simeq
 {\rm U}(1)_{A}^{\tau^{3}}
 \simeq
 S^{1}.
 \label{eq:neutral_pion_orbit}
\end{equation}
Equivalently, choosing $\Sigma=\boldsymbol{1}_{2}$ as a reference
vacuum, this orbit is represented by
\begin{equation}
 \Sigma_{\beta}
 =
 \exp(i\beta\tau_{3}),
 \qquad
 \beta\simeq\beta+2\pi .
 \label{eq:neutral_pion_vacuum_orbit}
\end{equation}
The charged-pion directions do not belong to this asymptotic
ground-state manifold.  In the magnetic background they are lifted
by Landau quantization, as can also be seen directly from the
charged-pion fluctuation spectrum~\cite{Brauner:2016pko}.

For the chiral spiral, a translation by $u$ is equivalent to a
uniform neutral-pion axial rotation:
\begin{align}
 \Sigma_{u}(z)
 &=
 \Sigma_{0}(z-u)
 =
 \Sigma_{0}(z)\exp(-iqu\tau_{3}).
 \label{eq:translation_internal_locking}
\end{align}
Thus the translational phason and the neutral-pion axial rotation are
not independent collective coordinates.  The symmetry relevant to
the spiral may be written schematically as
\begin{equation}
 \mathbb{R}_{z}\times {\rm U}(1)_{A}^{\tau^{3}}
 \longrightarrow
 \mathbb{R}_{\rm diag},
 \label{eq:spiral_symmetry_breaking}
\end{equation}
where $\mathbb{R}_{\rm diag}$ is generated by a simultaneous
translation and axial rotation that leaves the spiral invariant.
The manifold of degenerate spiral ground states is consequently
\begin{equation}
 \mathcal{M}_{\rm spiral}
 =
 \frac{
 \mathbb{R}_{z}\times {\rm U}(1)_{A}^{\tau^{3}}
 }{
 \mathbb{R}_{\rm diag}
 }
 \simeq
 S^{1},
 \label{eq:spiral_ground_state_manifold}
\end{equation}
and therefore
\begin{equation}
 \pi_{1}(\mathcal{M}_{\rm spiral})
 \simeq
 \mathbb{Z}.
 \label{eq:spiral_pi1}
\end{equation}

For a line defect with winding $n$, the asymptotic displacement may
be written as
\begin{equation}
 u(\theta)
 =
 \frac{n\ell}{2\pi}\theta,
 \label{eq:chiral_displacement_winding}
\end{equation}
so that
\begin{equation}
 \Sigma_{\infty}(z,\theta)
 =
 \Sigma_{0}(z)\exp(-in\theta\tau_{3}).
 \label{eq:chiral_phason_loop}
\end{equation}

In the chiral limit, the same line defect admits two equivalent
interpretations.  Geomet\-rically, it is a dislocation of the chiral
spiral: upon encircling the defect, the phase of the spatial
modulation winds by $2\pi n$.  At the same time, because translations
are locked to U$(1)_{A}^{\tau^{3}}$ rotations, the same configuration
is a neutral-pion vortex in the plane transverse to the defect.  At
fixed $z$, the factor $\exp(-in\theta\tau_{3})$ in
eq.~\eqref{eq:chiral_phason_loop} winds $n$ times around the
neutral-pion U$(1)_{A}^{\tau^{3}}$ orbit as $\theta$ varies from
$0$ to $2\pi$.  Thus, the chiral-limit dislocation may equivalently
be regarded as a neutral-pion vortex embedded in the uniform chiral
spiral.

It is important to distinguish the full target space from the asymptotic
ground-state manifold. Pointwise, the pion field takes values in
\begin{equation}
 \Sigma(\boldsymbol{x})\in {\rm SU}(2)\simeq S^{3},
 \qquad
 \pi_{1}[{\rm SU}(2)]=0.
 \label{eq:chiral_pointwise_target}
\end{equation}
The asymptotic field configuration, however, is restricted to the
ground-state manifold selected by the magnetic field.

To make this distinction explicit, consider the image in the target space of a circle encircling the vortex in the transverse plane. At fixed $z$, this image is the loop
\[
\theta\mapsto \exp(-in\theta\tau_{3}) .
\]
An explicit homotopy contracting this loop in the full ${\rm SU}(2)$ target space is
\begin{equation}
 H(s,\theta)
 =
 \cos s
 \left[
 \cos(n\theta)\boldsymbol{1}_{2}
 -
 i\sin(n\theta)\tau_{3}
 \right]
 +
 i\sin s\,\tau_{1},
 \qquad
 0\leq s\leq\frac{\pi}{2},
 \label{eq:would_be_phason_contraction}
\end{equation}
which satisfies
\begin{equation}
 H(0,\theta)
 =
 \exp(-in\theta\tau_{3}),
 \qquad
 H\left(\frac{\pi}{2},\theta\right)
 =
 i\tau_{1}.
 \label{eq:would_be_phason_contraction_endpoints}
\end{equation}
At $s=0$, $H(0,\theta)=\exp(-in\theta\tau_{3})$ is precisely the image in the target space of a loop encircling the vortex, with winding number $n$. As $s$ is increased, the loop is deformed
away from the neutral-pion circle into the charged-pion directions,
and at $s=\pi/2$ it becomes the $\theta$-independent configuration
$i\tau_{1}$.  
Thus $H(s,\theta)$ demonstrates explicitly that the image of the loop encircling the vortex is contractible in the full ${\rm SU}(2)$ target space.
This does not, however, provide an
allowed unwinding of the physical vortex in the magnetized theory.
The homotopy passes through charged-pion directions, which are not
degenerate asymptotic ground states in a nonzero magnetic field.
Consequently, eq.~\eqref{eq:would_be_phason_contraction} is not a
homotopy within the manifold of allowed finite-energy boundary
conditions.  The vanishing of $\pi_{1}[{\rm SU}(2)]$ therefore does
not imply the absence of a topological neutral-pion vortex in the
magnetized chiral theory.

The finite-mass and chiral-limit defects are both topological,
but the origin of their topological protection is different.
For $m_{\pi}\neq0$, the pion mass explicitly removes the continuous
neutral-pion axial degeneracy.  The CSL nevertheless spontaneously
breaks continuous translations to the discrete subgroup preserving
the lattice,
\begin{equation}
 \mathbb{R}_{z}
 \longrightarrow
 \ell\mathbb{Z},
\label{eq:massive_topology_translation_breaking}
\end{equation}
and the family of translated complete CSL profiles contains the
compact phason
\begin{equation}
 S^{1}_{\rm ph}
 =
 \mathbb{R}_{z}/\ell\mathbb{Z},
 \qquad
 \pi_{1}(S^{1}_{\rm ph})
 \simeq
 \mathbb{Z}.
 \label{eq:massive_topology_phason}
\end{equation}
The dislocation charge is therefore an emergent Burgers winding
associated with the crystalline order of the soliton lattice.

For $m_{\pi}=0$, by contrast, the lattice of localized sine-Gordon
solitons becomes the uniform spiral in
eq.~\eqref{eq:chiral_spiral}.  Translation and neutral-pion axial
rotation are then locked, so the translational phason no longer
exists as an independent factor.  Nevertheless, the exact
U$(1)_{A}^{\tau^{3}}$ symmetry selected by the magnetic field supplies
the compact ground-state orbit in
eq.~\eqref{eq:spiral_ground_state_manifold}, and the line defect
continues to carry an integer winding.

The role of the magnetic field is essential for this conclusion. At $B=0$ and $m_\pi=0$, the vacuum manifold coincides with the full chiral manifold SU$(2)\simeq S^{3}$, whose fundamental group vanishes as already noted in eq.~\eqref{eq:chiral_pointwise_target}. A neutral-pion string in the zero-field chiral theory is therefore an embedded, nontopological string. A nonzero magnetic field explicitly lifts the charged-pion directions and leaves the neutral U$(1)_{A}^{\tau^{3}}$ orbit as the relevant asymptotic ground-state manifold. Thus the magnetized chiral theory differs topologically from the zero-field theory even though the pointwise pion target space remains SU$(2)$.

An infinite straight chiral-limit defect behaves as a global
U$(1)$ string at large distances.  Its tension therefore grows
logarithmically,
\begin{equation}
 T_{\rm disl}
 \sim
 \pi f_{\pi}^{2}n^{2}
 \log\frac{R_{\rm IR}}{\xi},
 \label{eq:chiral_dislocation_tension}
\end{equation}
where $\xi$ is the core size and $R_{\rm IR}$ is an infrared cutoff.
This logarithmic behavior is consistent with the surviving
U$(1)$ winding of the asymptotic chiral spiral.

The change across the chiral limit can thus be summarized as
\begin{equation}
 \begin{split}
 m_{\pi}\neq0:
 &\qquad
 \text{emergent translational }S^{1}_{\rm ph}
 \quad\Longrightarrow\quad
 \text{Burgers winding},
 \\
 m_{\pi}=0:
 &\qquad
 \text{translation--axial-locked }U(1)
 \quad\Longrightarrow\quad
 \text{neutral-pion phase winding}.
 \end{split}
 \label{eq:topology_origin_change}
\end{equation}
The integer line-defect charge survives the chiral limit, while its
physical origin changes from emergent crystalline order to the
neutral-pion axial symmetry.

A broader comparison with line defects in Weyl charge-density waves and related systems is given in Appendix~\ref{app:topology_comparison}.

\subsection{Twisted circular edge dislocations, baryon number, and the
domain-wall Skyrmion transition}
\label{sec:chiral_twisted_ring}

A closed circular edge dislocation has finite energy.  The
charged-pion condensate in its core may carry an additional phase
winding along the major circle of the circular edge.  In terms of the
parametrization in eq.~\eqref{eq:Sigma}, the dislocation winding is
the winding of $\alpha$ around the minor circle, whereas the
charged-pion phase satisfies
\begin{equation}
 \phi(\vartheta+2\pi)
 =
 \phi(\vartheta)+2\pi N,
 \qquad
 N\in\mathbb{Z},
 \label{eq:ring_phase_winding}
\end{equation}
along the major circle parametrized by $\vartheta$ in
eq.~\eqref{eq:ring_coor}.

The cubic term in the WZW Lagrangian in
eq.~\eqref{eq:total_L2} assigns baryon number to this twisted circular
edge.  In differential-form notation, its contribution is, up to the
orientation convention,
\begin{equation}
 N_{B}
 =
 \pm\frac{1}{2\pi^{2}}
 \int f\,df\wedge d\alpha\wedge d\phi.
 \label{eq:twisted_ring_baryon_number}
\end{equation}
Since $f$ interpolates from $f=0$ in the charged-pion core to $f=1$
in the neutral-pion region, the two windings give
\begin{equation}
 |N_{B}|=|nN|.
 \label{eq:twisted_ring_NB}
\end{equation}
A minimally twisted circular edge with $|n|=|N|=1$ therefore carries
one unit of baryon number and provides a toroidal representative of
a Skyrmion.
Thus, it is a closed vortex Skyrmion 
\cite{Gudnason:2014hsa,Gudnason:2014jga,Gudnason:2016yix}.

The line-defect winding by itself does not prevent a closed
untwisted vortex loop from shrinking and annihilating: the
$\pi_{1}$ charge is measured by a loop linking the string and is not
an independent bulk charge of the entire closed configuration.
Once the additional winding $N$ is introduced, however, the
configuration carries the independent bulk topological charge
\begin{equation}
 N_{B}
 \in
 \pi_{3}[{\rm SU}(2)]
 \simeq
 \mathbb{Z},
 \label{eq:twisted_ring_pi3}
\end{equation}
which cannot be removed by simply shrinking the circular edge.

At finite baryon chemical potential, the relevant quantity is the
grand potential rather than the energy alone.  For a circular edge
with windings $(n,N)$ and radius $R$, we write
\begin{equation}
 \Omega_{n,N}(R)
 =
 E_{n,N}(R)-\mu_{B}N_{B},
 \qquad
 N_{B}=nN,
 \label{eq:twisted_ring_grand_potential}
\end{equation}
where the orientation of the two windings has been chosen such that
$\mu_{B}N_{B}>0$.  For fixed winding numbers $(n,N)$, the radius $R$ of the circular edge is not fixed a priori and should be determined energetically. We therefore define the minimal grand-potential cost in this winding sector by
\begin{equation}
 \Delta\Omega_{n,N}
 =
 \min_{R}\Omega_{n,N}(R).
 \label{eq:ring_nucleation_cost}
\end{equation}
For $\Delta\Omega_{n,N}>0$, the background chiral spiral is stable
against the spontaneous creation of this circular edge, although a
positive-energy circular edge may still exist as an excitation.
When
\begin{equation}
 \Delta\Omega_{1,1}=0,
 \label{eq:ring_transition_condition}
\end{equation}
the minimally twisted circular edge becomes gapless as a nucleated
object.  Beyond this point,
\begin{equation}
 \Delta\Omega_{1,1}<0,
 \label{eq:negative_ring_grand_potential}
\end{equation}
its creation lowers the grand potential, and the chiral-limit CSL
becomes unstable toward the nucleation and proliferation of baryonic
twisted dislocation loops.

A phase transition driven by the proliferation of dislocation loops
is familiar in conden\-sed matter physics.  In three-dimensional solids
and smectics, melting has been discussed in terms of the proliferation
of dislocation loops
\cite{Helfrich:1978,PhysRevB.24.363,Moreau_2006,1520312}.
The analogy is geometric: in both cases, closed dislocation lines
become the relevant large-scale excitations and their proliferation
disorders or reorganizes the translationally modulated state.
The microscopic driving mechanisms are nevertheless different.
In the conventional condensed-matter setting, thermal fluctuations
and entropy compete with the elastic energy of dislocation loops,
whereas in the present zero-temperature grand-canonical setting the
baryon chemical potent\-ial lowers the grand potential of a twisted loop through its WZW-induced baryon number.

The minimally twisted circular edge is not only a dislocation loop
but also a unit Skyrmion.  Its negative-grand-potential condition is
therefore the bulk dislocation-loop representation of the
Skyrmion-nucleation instability that leads from the CSL to the DWSk phase.  In the worldvolume description of
a chiral soliton, the same excitation is represented by a
$\mathbb{C}P^{1}$ lump, which can be interpreted as a
superconducting circular edge.  The condition that the lump energy
becomes negative determines the phase boundary between the CSL and
DWSk phases~\cite{Eto:2025fkt}. We therefore expect that a complete calculation of the grand potential of the minimally twisted dislocation loop should reproduce the chiral-limit phase boundary in eq.~\eqref{eq:DWSk_transition_chiral_limit}: namely, the condition $\Delta\Omega_{1,1}=0$ should occur at
\begin{equation}
 \mu_B^{\rm c}
 =
 \sqrt{\frac{8\pi^4 f_\pi^4}{eB}}.
\end{equation}
Establishing this equivalence explicitly requires the full energy $E_{1,1}(R)$, including the relevant core and electromagnetic contributions, and is left for future work.
Thus, in the chiral limit, the onset
condition in eq.~\eqref{eq:ring_transition_condition} admits the
equivalent geometrical interpretation
\begin{equation}
 \text{CSL}
 \quad\longrightarrow\quad
 \text{proliferation of baryonic twisted dislocation rings}
 \quad\longrightarrow\quad
 \text{DWSk phase}.
 \label{eq:ring_to_DWSk_transition}
\end{equation}

It is natural to expect that a related dislocation-loop description
exists also for $m_{\pi}\neq0$, where the CSL consists of localized
sine-Gordon solitons and the DWSk phase is more directly described as
Skyrmions living on the soliton sheets.  However, the finite-mass
extension is not obtained by simply continuing
eq.~\eqref{eq:twisted_ring_grand_potential}.  A literal circular edge
dislocation then opens a hole in a localized soliton sheet and
changes its area.  Its grand potential receives competing
contributions from the dislocation line tension, the removed or
deformed soliton-sheet energy, the charged-pion core and
electromagnetic fields, the twist energy, and interactions with
neighboring solitons in the CSL.  Consequently, the precise relation
between a finite-mass twisted circular edge dislocation and the known
domain-wall Skyrmion, as well as the derivation of the finite-mass
CSL--DWSk phase boundary in the dislocation-loop language, require a
separate analysis and are left for future work.

\section{Summary and Discussion}\label{sec:summary}

Neutral-pion strings, which are unstable in the homogeneous vacuum at nonzero pion mass because they are attached to domain walls, can become topologically protected dislocations when embedded in the CSL.
In this work, we have constructed and studied edge, screw, and circular edge dislocations of the neutral-pion CSL in two-flavor ChPT supplemented by the WZW term. For nonzero pion mass, the periodic CSL possesses an independent compact translational phason, whose winding classifies the dislocations by an integer Burgers charge \(n\). Resolving the neutral-pion defect with a charged-pion core leaves a localized compact phase, for which we derived an effective theory on the dislocation. 
The WZW coupling at finite baryon chemical potential favors a spatial gradient of this phase, producing persistent electromagnetic currents along straight edge and screw dislocations. For these infinite straight defects, the integrated current has the universal magnitude $e\mu_B|n|/(2\pi)$. A circular edge dislocation is qualitatively different because the compact charged-pion phase is constrained to an integer winding sector. Its circulating current therefore acquires the same branch structure as the persistent current of a superconducting ring threaded by magnetic flux: it depends on the mismatch between the integer winding and the enclosed flux, and neighboring branches are connected by phase slips. 
The WZW term further biases these winding sectors at finite baryon chemical potential, while each winding sector carries a different baryon number. Thus the circular dislocation realizes an anomaly-biased Little--Parks-type system in which superconducting phase slips are simultaneously transitions between baryon-number sectors.

We further clarified how the origin of the topology changes between the massive CSL and its chiral-limit spiral. In the massive CSL, the dislocation is protected by the compact translational phason of the emergent soliton lattice. In the chiral limit, translations become locked to neutral-pion axial rotations and the independent phason circle is lost as a separate collective coordinate. Nevertheless, the translation--axial-locked ground-state manifold remains an $S^{1}$, so that the line defect remains topological and can equivalently be regarded as a neutral-pion vortex of the chiral spiral. Thus the integer topological charge survives the chiral limit, while its physical origin changes from a Burgers winding of the emergent lattice to a winding of the neutral-pion axial phase. A closed dislocation with an additional charged-phase winding $N$, however, carries the independent bulk Skyrmion charge $N_B=nN$, up to the orientation convention. This gives a geometrical interpretation of the chiral-limit CSL-DWSk instability in terms of the nucleation and proliferation of baryonic twisted dislocation loops. Together, these results show how emergent crystalline order, charged-pion core d.o.f., and the chiral anomaly combine to endow QCD dislocations with both electromagnetic transport and baryon number.

Several directions remain for future work. A self-consistent determination of the pion profiles and electromagnetic fields would allow the core size, line tension, and current backreaction to be treated beyond the prescribed profiles employed here. The charged-pion fluctuation spectrum around a chiral-limit dislocation would further determine its core structure and excitation spectrum.
For circular edge dislocations at nonzero pion mass, accounting for the deformation of the soliton sheet, electromagnetic energy, and interactions with neighboring solitons is necessary to establish their quantitative relation to domain-wall Skyrmions and the CSL-DWSk phase boundary. Beyond static configurations, an effective theory coupling dislocation motion, the CSL phason, and the localized charged phase could describe how current and baryon number are transported during loop nucleation and reconnection. 

The biased winding structure also suggests a possible dynamical picture for circular dislocations. Since an elementary phase slip, $N\to N\pm1$, changes the baryon number by $|\Delta N_B|=|n|$, successive phase slips of a unit dislocation may be viewed as a stepwise charging of the loop by individual units of baryon number. If the radius is allowed to relax after each transition, the preferred loop size may change together with the winding sector; in the large-$R$ regime, the branch-center condition in eq.~\eqref{eq:circular-flux-quantization} suggests $R_N^2\simeq 2N/(eB)$ at fixed magnetic field. The actual transition dynamics is not captured by the present phase-only theory, since a phase slip requires local suppression of the charged-pion condensate. For sufficiently large baryon chemical potential, the WZW-induced bias may eventually eliminate the metastability of a winding sector, potentially leading to a cascade of phase slips, runaway baryon charging, and loop expansion. Determining whether such a regime occurs, and how it connects to the nucleation and proliferation of baryonic dislocation loops toward the DWSk phase, requires the amplitude dynamics of the charged-pion core together with the radial dynamics of the loop.

Finally, quantum and thermal fluctuations of the compact core phase, including transiti\-ons between winding sectors, would clarify the persistence and relaxation of the supercurren\-ts and whether interacting dislocations can support collective superconducting transport.
Possible astrophysical implications are also worth exploring. Since the CSL is expected to arise in dense QCD matter subject to sufficiently strong magnetic fields, as may occur in magnetized neutron stars, its dislocations could provide localized superconducting channels carrying both electromagnetic current and baryon number. Whether such defects can be produced and survive under realistic neutron-star conditions, and whether their collective dynamics can affect magnetic-field evolution or transport, requires a treatment of spatially varying magnetic fields, finite temperature, and realistic dense-matter environments.

\section*{Acknowledgments}

This work is supported in part by JSPS Grant-in-Aid for Scientific Research KAKENHI Grant No. JP22H01221 and JP23K22492 (M.~E. and M.~N.). 
This work is also supported in part by the WPI program ``Sustainability with Knotted Chiral Meta Matter (WPI-SKCM$^2$)'' at Hiroshima University. P.C. would further like to acknowledge support from the Research Start-up Support Fund of WPI-SKCM$^2$.

\begin{appendix}
\section{Comparison of line-defect topology}
\label{app:topology_comparison}

\label{sec:U1_CDW_comparison}

It is useful to compare the origin of the line-defect topology in a
generic incommensurate Weyl CDW, in the massless QCD spiral, and in
the massive QCD CSL.  For a nonvanishing CDW amplitude, one may write
\begin{equation}
 \Delta_{\rm CDW}(\boldsymbol{x})
 =
 |\Delta_{\rm CDW}|
 \exp\left[
 i\boldsymbol{Q}\cdot\boldsymbol{x}
 +i\theta(\boldsymbol{x})
 \right].
 \label{eq:sec6_Weyl_CDW_order}
\end{equation}
The background $\boldsymbol{Q}\cdot\boldsymbol{x}$ is a uniform phase
rotation.  A CDW dislocation is produced by
\begin{equation}
 \frac{1}{2\pi}
 \oint_{\mathcal C}d\theta
 =
 n,
 \qquad
 n\in\mathbb{Z}.
 \label{eq:sec6_Weyl_CDW_winding}
\end{equation}
Since the asymptotic CDW vacuum manifold at fixed amplitude is
already U$(1)$, this is an ordinary phase vortex placed on top of a
uniformly modulated background
\cite{PhysRevB.87.161107,Roy:2014mia,
PhysRevB.102.115159,Gooth:2019}.  In this sense, the dislocation
topology is inherited directly from the microscopic CDW order
parameter.  A similar basic phase-field description applies to
one-component incommensurate density waves and to the conventional
complex-order-parameter description of smectics
\cite{Kamien_2016,Kamien_2006}, although the physical boundary
conditions of smectics distinguish edge and screw defects more
sharply.  Multicomponent pair-density-wave states provide a more
complicated variant, in which dislocations can be tied to fractional
superconducting vortices~\cite{Agterberg_2008}.\footnote{
The atomic-lattice screw dislocation studied together with a
dynamical axion string in ref.~\cite{PhysRevB.94.085102} should be
distinguished from the CDW dislocation itself: the former is a
torsional defect of the underlying crystal, whereas the latter is a
vortex of the complex CDW order parameter.
}

At $B=0$ in massless two-flavor QCD, the neutral-pion circle is only
an embedded submanifold of the full chiral vacuum manifold
${\rm SU}(2)\simeq S^{3}$.  Accordingly,
eq.~\eqref{eq:chiral_pointwise_target} shows that a neutral-pion string
is not absolutely topological.

The situation changes in a nonzero magnetic field.  The magnetic
field explicitly reduces the chiral symmetry to
U$(1)_{V}^{\tau^{3}}\times U(1)_{A}^{\tau^{3}}$, and the surviving
axial orbit is the neutral-pion circle.  The chiral spiral
\begin{equation}
 \Sigma_{0}(z)
 =
 \exp(iqz\tau_{3})
 \label{eq:sec6_uniform_QCD_spiral}
\end{equation}
locks this internal U$(1)_{A}^{\tau^{3}}$ rotation to translation.
The corresponding line defect is therefore a vortex of the
translation--axial-locked phase.  Geometrically it is a dislocation
of the spiral, while topologically its integer charge is inherited
from the surviving neutral-pion U$(1)$ ground-state orbit.

A nonzero pion mass changes the situation again. The mass term explicitly removes the continuous neutral-pion axial degeneracy, while the modulated solution becomes a periodic array of localized sine-Gordon solitons. As discussed in sec.~\ref{sec:translation_chiral_locking}, the resulting CSL possesses the compact translational phason
$S_{\rm ph}^{1}\simeq \mathbb{R}_{z}/\ell\mathbb{Z}$, whose winding gives the Burgers charge. This $S_{\rm ph}^{1}$ is a collective-coordinate space of periodic solutions rather than an internal U$(1)$ orbit of the microscopic pion field. Accordingly, the massive QCD dislocation is topological because of the emergent crystalline order of the CSL.

\begin{table}[t]
 \centering
 \small
 \renewcommand{\arraystretch}{1.35}
 \begin{tabular}{
 p{0.19\textwidth}
 p{0.35\textwidth}
 p{0.36\textwidth}}
 \hline
 System
 &
 Relevant asymptotic manifold
 &
 Origin and status of the line defect
 \\
 \hline
 Generic incommensurate Weyl CDW
 &
 U$(1)_{\rm CDW}$ at fixed nonzero amplitude, with
 $\Delta_{\rm CDW}\sim
 e^{i(\boldsymbol{Q}\cdot\boldsymbol{x}+\theta)}$
 &
 $\pi_{1}({\rm U}(1)_{\rm CDW})=\mathbb{Z}$.
 The dislocation is an ordinary CDW-phase vortex on a uniform
 phase-gradient background.
 \\
 \hline
 Massless two-flavor QCD at $B=0$
 &
 ${\rm SU}(2)\simeq S^{3}$
 &
 $\pi_{1}[{\rm SU}(2)]=0$.
 The neutral-pion string is an embedded, nontopological defect.
 \\
 \hline
 Massless two-flavor QCD spiral at $B\neq0$
 &
 $\left[
 \mathbb{R}_{z}\times {\rm U}(1)_{A}^{\tau^{3}}
 \right]/\mathbb{R}_{\rm diag}
 \simeq S^{1}$
 &
 $\pi_{1}=\mathbb{Z}$.
 The defect is a genuine topological vortex of the
 translation--axial-locked phase and geometrically a dislocation of
 the spiral.
 \\
 \hline
 Massive two-flavor QCD CSL
 &
 $S^{1}_{\rm ph}
 =
 \mathbb{R}_{z}/\ell\mathbb{Z}$
 in the space of translated periodic profiles
 &
 $\pi_{1}(S^{1}_{\rm ph})=\mathbb{Z}$.
 The dislocation is a genuine topological defect generated by the
 emergent crystalline order.
 \\
 \hline
 \end{tabular}
 \caption{Comparison of the origin of line-defect topology in a
 generic Weyl CDW, massless two-flavor QCD with and without a
 magnetic field, and the massive two-flavor QCD CSL.}
 \label{tab:dislocation_topology_comparison}
\end{table}

The contrast is summarized in
table~\ref{tab:dislocation_topology_comparison}.  In a Weyl CDW, the
compact phase is already part of the microscopic CDW order parameter.
In massless QCD at zero magnetic field, the neutral-pion circle is
embedded in the simply connected chiral manifold and does not protect
a string.  In magnetized massless QCD, the magnetic field selects the
neutral-pion axial U$(1)$ and the spiral locks this internal phase to
translation, so that a genuine topological line defect survives.  In
the massive CSL, by contrast, the internal axial U$(1)$ is explicitly
broken by the pion mass and the topology is instead generated by the
compact translational phason of the emergent soliton lattice.  Thus
the chiral limit does not eliminate the integer line-defect charge;
it changes its origin from emergent crystalline topology to a
translation--axial-locked internal U$(1)$ topology.

\end{appendix}

\bibliographystyle{JHEP}
\bibliography{references}

\end{document}